\documentclass[onefignum,onetabnum]{siamonline250211}

\usepackage{lipsum}
\usepackage[caption=false]{subfig}
\usepackage{amsfonts}
\usepackage{graphicx}
\usepackage{epstopdf}
\usepackage{algorithmic}
\ifpdf
  \DeclareGraphicsExtensions{.eps,.pdf,.png,.jpg}
\else
  \DeclareGraphicsExtensions{.eps}
\fi

\usepackage{enumitem}
\setlist[enumerate]{leftmargin=.5in}
\setlist[itemize]{leftmargin=.5in}

\newsiamremark{remark}{Remark}
\newsiamremark{hypothesis}{Hypothesis}
\crefname{hypothesis}{Hypothesis}{Hypotheses}
\newsiamthm{claim}{Claim}
\newsiamremark{fact}{Fact}
\crefname{fact}{Fact}{Facts}

\headers{Uncertainty propagation with neural uncertainty embedding}{M. Hassanaly, et al.}

\title{Uncertainty propagation through expensive forward models with\\ neural uncertainty embedding\thanks{Submitted to the editors DATE.
\funding{This work was funded by the U.S. Department of Energy, through the Advanced Scientific Computing Research (ASCR) program.}}}

\author{Malik Hassanaly\thanks{Computational Science Center, National Laboratory of the Rockies, Golden, CO (\email{malik.hassanaly@nlr.gov}, \email{mopraks@gmail.com}, \email{julie.bessac@nlr.gov}, \email{juliane.mueller@nlr.gov}, \email {hgangwar@asu.edu}).}
\and Prakash Mohan \footnotemark[2]
\and Julie Bessac \footnotemark[2]
\and Harsh Gangwar \footnotemark[2]
\and Graham T. Pash \thanks{Laboratory for Information and Decision Systems, Massachusetts Institute of Technology (\email{gtpash@mit.edu}).}
\and Michael E. Mueller \footnotemark[2]~\thanks{Mechanical and Aerospace Engineering, Princeton University (\email{muellerm@princeton.edu}).}
\and Juliane Mueller \footnotemark[2]}

\usepackage{amsopn}

\usepackage{tikz}
\usepackage{etoolbox}
\newrobustcmd*{\myVtriangle}[2]{\tikz{\filldraw[draw=#1,fill=#2] (0cm,0.2cm) --
(0.2cm,0.2cm) -- (0.1cm,0cm) -- (0cm,0.2cm);}}
\newrobustcmd*{\mythickVtriangle}[2]{\tikz{\filldraw[line width=0.3mm,draw=#1,fill=#2] (0cm,0.2cm) --
(0.2cm,0.2cm) -- (0.1cm,0cm) -- (0cm,0.2cm);}}
\newrobustcmd*{\mythickErrorVtriangle}[2]{\tikz{\filldraw[line width=0.3mm,draw=#1,fill=#2] (-0.05cm,0.05cm) --
(0.05cm,0.05cm) -- (0cm,-0.05cm) -- (-0.05cm,0.05cm);  \draw[draw=#1] (0.0cm, -0.12cm) -- (0.0cm, 0.12cm) ; \draw[draw=#1] (-0.06cm, 0.12cm) -- (0.06cm, 0.12cm); \draw[draw=#1] (-0.06cm, -0.12cm) -- (0.06cm, -0.12cm)    }}
\newrobustcmd*{\mytriangle}[2]{\tikz{\filldraw[draw=#1,fill=#2] (0.0cm,0.0cm) --
(0.2cm,0cm) -- (0.1cm,0.2cm) -- (0cm,0cm);}}
\newrobustcmd*{\mysquare}[2]{\tikz{\draw[draw=#1,fill=#2] (0cm,0cm)
rectangle (0.2cm,0.2cm)}}
\newrobustcmd*{\mythicktriangle}[2]{\tikz{\filldraw[line width=0.3mm,draw=#1,fill=#2] (0.0cm,0cm) --
(0.2cm,0cm) -- (0.1cm,0.2cm) -- (0.0cm,0cm);}}
\newrobustcmd*{\mythicksquare}[2]{\tikz{\draw[line width=0.3mm,draw=#1,fill=#2] (0cm,0cm)
rectangle (0.2cm,0.2cm)}}
\newrobustcmd*{\mybarredtriangle}[2]{\tikz{\draw[draw=#1,fill=#2] (0,0) --
(0.2cm,0) -- (0.1cm,0.2cm) -- (0cm,0cm); \draw[draw=#1] (-0.1cm, 0.07cm) -- (0.3cm, 0.07cm)}}
\newrobustcmd*{\mythickbarredtriangle}[2]{\tikz{\draw[line width=0.3mm,draw=#1,fill=#2] (0,0) --
(0.2cm,0) -- (0.1cm,0.2cm) -- (0cm,0cm); \draw[draw=#1] (-0.1cm, 0.07cm) -- (0.3cm, 0.07cm)}}
\newrobustcmd*{\mybarredsquare}[2]{\tikz{\draw[draw=#1,fill=#2] (0,0)
rectangle (0.2cm,0.2cm); \draw[draw=#1] (-0.1cm, 0.1cm) -- (0.3cm, 0.1cm)}}
\newrobustcmd*{\mythickbarredsquare}[2]{\tikz{\draw[line width=0.3mm,draw=#1,fill=#2] (0,0)
rectangle (0.2cm,0.2cm); \draw[draw=#1] (-0.1cm, 0.1cm) -- (0.3cm, 0.1cm)}}
\newrobustcmd*{\mybarredcircle}[2]{\tikz{\draw[draw=#1,fill=#2] (0,0)
circle (0.1cm); \draw[draw=#1] (-0.2cm, 0.0cm) -- (0.2cm, 0.0cm)}}
\newrobustcmd*{\mythickbarredcircle}[2]{\tikz{\draw[line width=0.3mm,draw=#1,fill=#2] (0,0)
circle (0.1cm); \draw[draw=#1] (-0.2cm, 0.0cm) -- (0.2cm, 0.0cm)}}
\newrobustcmd*{\mythickErrorcircle}[2]{\tikz{\draw[line width=0.3mm,draw=#1,fill=#2] (0,0)
circle (0.06cm); \draw[draw=#1] (0.0cm, -0.12cm) -- (0.0cm, 0.12cm) ;   \draw[draw=#1] (-0.06cm, 0.12cm) -- (0.06cm, 0.12cm); \draw[draw=#1] (-0.06cm, -0.12cm) -- (0.06cm, -0.12cm)    }}
\newrobustcmd*{\mythickErrortriangle}[2]{\tikz{\draw[line width=0.3mm,draw=#1,fill=#2] (0.0cm,-0.05cm) --
(0.15cm,-0.05cm) -- (0.075cm,0.1cm) -- (0.0cm,-0.05cm);  \draw[draw=#1] (0.075cm, 0.1cm) -- (0.075cm, 0.15cm); \draw[draw=#1] (0.075cm, -0.05cm) -- (0.075cm, -0.1cm); \draw[draw=#1] (0.0cm, 0.15cm) -- (0.15cm, 0.15cm); \draw[draw=#1] (0.0cm, -0.1cm) -- (0.15cm, -0.1cm); } }
\newrobustcmd*{\mydashedline}[1]{\tikz{\draw[draw=#1] (-0.2cm, 0.2cm) -- (-0.1cm, 0.2cm); \draw[draw=#1] (-0.0cm, 0.2cm) -- (0.1cm, 0.2cm)}}
\newrobustcmd*{\mythickcross}[1]{\tikz{\draw[line width=0.3mm,draw=#1] (0,0) --
(0.2cm,0); \draw[line width=0.3mm,draw=#1] (0.1cm,-0.1cm) -- (0.1cm,0.1cm);}}
\newrobustcmd*{\mybarredcross}[1]{\tikz{\draw[line width=0.3mm,draw=#1] (0,0) --
(0.2cm,0); \draw[line width=0.3mm,draw=#1] (0.1cm,-0.1cm) -- (0.1cm,0.1cm); \draw[draw=#1] (-0.1cm,0) -- (0.3cm,0);}}
\newrobustcmd*{\myline}[1]{\tikz{\draw[draw=#1] (-0.15cm, 0.1cm) -- (0.15cm, 0.1cm);\draw[line width=0.3mm,draw=#1] (-0.0cm, 0.0cm);}}
\newrobustcmd*{\mythickline}[1]{\tikz{\draw[line width=0.3mm,draw=#1] (-0.15cm, 0.1cm) -- (0.15cm, 0.1cm);\draw[line width=0.3mm,draw=#1] (-0.0cm, 0.0cm);}}
\newrobustcmd*{\mythickdashedline}[1]{\tikz{\draw[line width=0.3mm,draw=#1] (-0.2, 0.1cm) -- (-0.1cm, 0.1cm); \draw[line width=0.3mm,draw=#1] (-0.0cm, 0.1cm) -- (0.1cm, 0.1cm); \draw[line width=0.3mm,draw=#1] (-0.0cm, 0.0cm);}}
\newrobustcmd*{\mythickdasheddottedline}[1]{\tikz{\draw[line width=0.3mm,draw=#1] (-0.22, 0.1cm) -- (-0.13cm, 0.1cm); \draw[line width=0.3mm,draw=#1] (-0.085cm, 0.1cm) -- (-0.055cm, 0.1cm); \draw[line width=0.3mm,draw=#1] (-0.01cm, 0.1cm) -- (0.08cm, 0.1cm); \draw[line width=0.3mm,draw=#1] (-0.0cm, 0.0cm);}}
\newrobustcmd*{\mycircle}[2]{\tikz{\draw[draw=#1,fill=#2] (0,0)
circle (0.1cm);}}
\newrobustcmd*{\mythickcircle}[2]{\tikz{\draw[line width=0.3mm,draw=#1,fill=#2] (0,0)
circle (0.1cm);}}
\newrobustcmd*{\mydot}[1]{\tikz{\draw[line width=0.3mm,draw=#1] (0,0)
circle (0.025cm);}}

\begin{document}

\maketitle

\begin{abstract}
Propagating uncertainty through expensive forward models can become computationally intractable, even with a moderate number of uncertain inputs. Here, we recognize that uncertain inputs, even when numerous, can affect a quantity of interest only through an \textit{intermediate quantity}. In this case, it becomes possible to reduce the dimension of the stochastic space through a physics-informed approach, which we call \textit{neural uncertainty embedding} (NUE). The approach offers two main advantages: 1) since the uncertainty embedding uses a physics-informed loss, it does not rely solely on potentially expensive-to-acquire data; 2) integration of the embedding through an intermediate quantity means that the embedding is agnostic to the quantity of interest. With an appropriate physics-loss choice, uncertainty embedding can be non-intrusive and be easily integrated into existing codes. Theoretical guarantees about the error induced by the embedding on the distribution of the quantity of interest are also derived in the case of steady and unsteady dynamical systems. The approach is demonstrated on a chaotic Lorenz 63 system, a steady Burgers equation, and a turbulent channel flow with the Spalart--Allmaras model. In all cases, a single forward-model solve is sufficient to construct an embedding that reproduces the distribution of every quantity of interest considered. Applied to a Bayesian neural net closure, the embedding reduces the stochastic dimension from 1523 to 1 and outperforms active subspace approaches. 
\end{abstract}

\begin{keywords}
Uncertainty propagation, dimension reduction, stochastic space embedding, physics-informed  \allowbreak learning
\end{keywords}

\begin{MSCcodes}
65C20, 65C05, 35R60, 68T07
\end{MSCcodes}

\section{Introduction}

Decision-making based on predictive models inevitably requires predictions that are uncertainty-aware. In some cases, merely quantifying uncertainty in model inputs through, for example, a Bayesian inference procedure is sufficient~\cite{yu2025state,liu2026bayesian}. However, frequently it is the pushforward of the associated uncertainty through the forward model that ultimately informs decision-making~\cite{poljak2018stochastic,jones2019multi,mueller2018model}.

In this work, we consider the propagation of uncertainty from random inputs (also referred to as stochastic parameters~\cite{schwab2011sparse}) through an expensive numerical model. The uncertain inputs $\xi$ take values in $\Xi\subseteq\mathbb{R}^{\dim(\xi)}$ and are distributed according to a probability measure $p_{\xi}$. We assume that $p_{\xi}$ is known and can be sampled. The expensive numerical model is a measurable map $\mathcal{M}:\Xi\to\mathcal{U}$, that deterministically maps an input to the model solution. A measurable quantity of interest (QoI) $q:\mathcal{U}\to\mathbb{R}$ extracts the relevant quantity for decision-making from the solution. 

The objective of uncertainty propagation is to approximate the distribution of the QoI,  i.e., the pushforward measure $\mu_q = (q\circ\mathcal{M})_{\#}p_{\xi}$, defined by 
\begin{equation}\label{eq:pushforward}
  (q\circ\mathcal{M})_{\#}p_{\xi}\,(A) = p_{\xi}\big(\{\xi\in\Xi : q(\mathcal{M}(\xi))\in A\}\big)
\end{equation}
for any $A\subseteq\mathbb{R}$.

The simplest approach to approximate $(q \circ \mathcal{M})_{\#} p_{\xi}$ is to perform Monte Carlo (MC) sampling, i.e., use the empirical measure of $q(\mathcal{M}(\xi_j))$, $\xi_j\sim p_{\xi}$. The MC convergence rate has the advantage of not depending on $\dim(\xi)$~\cite{caflisch1998monte}, and the empirical measure converges to $(q\circ\mathcal{M})_\#p_{\xi}$ \cite{fournier2015rate}. However, the slow convergence rate of MC may be impractical for many problems where the forward model is expensive to evaluate. In this setting, MC estimators can be made tractable by constructing a cheap surrogate of $(q \circ \mathcal{M})$ \cite{khalil2015uncertainty, masquelet2017uncertainty,tripathy2018deep}. However, building a surrogate general enough to account for all uncertain parameter variations still requires many forward model evaluations, especially if  $\dim(\xi)$ is large \cite{ernst2024uncertainty}. 

Another approach to uncertainty propagation is the stochastic Galerkin approach, which includes intrusive polynomial chaos expansion \cite{najm2009uncertainty}. The approach expands the stochastic solution $\mathcal{M}(\xi)$ into a truncated series of orthogonal polynomials. Then, by demanding that the residual of the governing equation is orthogonal to the polynomial basis, one can obtain the coefficients of a truncated expansion for the solution state. Though stochastic Galerkin methods do not need forward solve samples \cite{najm2009uncertainty}, they are also intrusive and can require inverting large matrices whose sizes depend on $\dim(\xi)$. 

A third class of methods is the class of stochastic collocation methods, which are non-intrusive (do not require modifying the numerical solvers) and only rely on evaluating $(q\circ \mathcal{M})$ at strategic locations in the stochastic space ($\Xi$) \cite{babuvska2007stochastic}. In the original formulation of stochastic collocation, the number of collocation points grew exponentially large with $\dim(\xi)$ \cite{nobile2008sparse}. Though sparse-grid methods partially address this issue \cite{smolyak1963quadrature, nobile2008sparse}, large $\dim(\xi)$ always increases the computational burden of stochastic collocation methods \cite{ernst2024uncertainty}. In practice, stochastic collocation is more often used than stochastic Galerkin approaches \cite{poljak2018stochastic} but requires some form of computational cost management either through the model fidelity \cite{jones2019multi} or through dimension reduction of $\xi$ \cite{mueller2013chemical}.

In Bayesian inverse modeling, reducing the dimensions of the stochastic space has received significant attention, often to address the problem of inverse field inference. In particular, likelihood-informed sampling \cite{cui2016scalable,cui2022unified} and diagnostic matrices \cite{baptista2024dimension,baptista2022gradient} have shown great potential to make high-dimensional posterior inference tractable. Separately, active subspace approaches have been shown beneficial to accelerate and regularize Markov chain Monte Carlo (MCMC) in high dimensions \cite{constantine2016accelerating,constantine2014active}  and train Bayesian neural networks \cite{jantre2023learning}. The regularization benefits of reducing the stochastic space's dimension have also been observed in the context of importance sampling \cite{agapiou2017importance}. 

In the context of uncertainty propagation, the computational benefits associated with reducing the stochastic space dimension have also been observed and exploited. Using active subspaces, Constantine et al. \cite{constantine2015exploiting} were able to identify an active direction within the uncertain input space of scramjet model. By sampling the active direction only, it was possible to propagate the input's uncertainty to a quantity of interest. Through sensitivity analysis, Farcas et al.~\cite{farcacs2022general} showed that they could prioritize sampling inputs that most affect a quantity of interest. Mueller et al. \cite{mueller2013chemical} recognized that the effect of chemical kinetics on density would dominate the predictions, and therefore performed stochastic collocation along the density variable alone. 

Unless uncertain inputs are correlated \cite{ghanem2003stochastic}, existing embedding strategies for uncertainty propagation through expensive forward models usually rely on data pairs $\left(\xi, q(\mathcal{M}(\xi))\right)$, which is a scarce resource. As a result, more complex embeddings than the ones aforementioned are difficult to construct \cite{zhang2019learning}. A second limitation of these embeddings is that they are specific to the quantity of interest. A new embedding, and therefore new data pairs, is needed for every QoI. This is problematic in multi-objective optimization under uncertainty, where several QoIs definitions are often explored along a Pareto front~\cite{cook2020design}.

\paragraph{Main contributions}
In this work, we propose \textit{neural uncertainty embedding} (NUE), a method that reduces the dimension of the stochastic space before propagating uncertainty through an expensive forward model. An embedding maps the uncertain inputs $\xi$ to lower-dimensional variables $\xi'$, so that uncertainty only needs to be propagated over $\xi'$. NUE exploits the fact that, in many models, the uncertain inputs $\xi$ affect the solution only through an \textit{intermediate quantity} $\chi$. If $\chi$ is an internal operation of the expensive numerical model (such as a source term or a closure), its algebraic form is known, and an embedding can be constructed with physics-informed losses \cite{raissi2019physics}, which need little to no data \cite{sun2020surrogate}. An encoder $g$ and a decoder $g^\dagger$ can be trained so that $\chi(s, (g^\dagger \circ g)(\xi))\approx\chi(s,\xi)$ over the local state features $s$, with $\dim (g(\xi))<\dim(\xi)$. Importantly, the embedding does not depend on $q$, which means that the same embedding serves any QoI. We derive error bounds on the resulting QoI distribution for steady and unsteady systems. The implementation of our approach is made available at \url{https://github.com/ASCR-DS4MEMS/FUNNELUP}.

The paper is organized as follows. \Cref{sec:method} formalizes the problem setting and the proposed embedding method. \Cref{sec:errorbounds} provides a theoretical justification for our embedding method. \Cref{sec:experiments} demonstrates the uncertainty embedding approach on several canonical cases. Conclusions are provided in \Cref{sec:conclusions}.

\section{Problem setup and method}\label{sec:method}

\paragraph{A practical analogy}

Before formally defining the problem, we outline an analogy whose components will be used to anchor the following definitions into a practical example. The analogy we propose is that of a three-dimensional large-eddy simulation (LES) of a low-Mach and constant density turbulent flow field. In this case, the system's state is defined by four fields (three dimensional velocity, and pressure). The governing equations are spatially filtered and a closure term arises because of the non-linear convective term of the Navier-Stokes equations \cite{lesieur1996new}.   
A typical model that is employed to solve the closure problem is the Smagorinsky model \cite{smagorinsky1963general}. It consists of replacing the unclosed term with a turbulent viscous term where the viscosity is $\nu_{\rm t} = C_s \Delta^2 \rm{\overline{S}} $, where $\Delta$ is the spatial filter size, $\rm{\overline{S}}$ is the local strain rate tensor magnitude, derived from the resolved state, and $C_s$ is an empirical coefficient. If $C_s$ is an input parameter that is subject to uncertainty ($C_s$ plays the role of $\xi$), it only affects the state through $\nu_{\rm t}$. In this case, $\nu_{\rm t}$ is an intermediate quantity, whose existence can be taken advantage of.

\paragraph{The intermediate quantity hypothesis}
Let $u\in\mathbb{R}^N$ be a discretized state, with $N=N_g \times N_v$ ($N_g$ grid points and $N_v$ variables per grid point). At each grid point $i$, we define a local feature map $s_i:\mathbb{R}^N\to\mathbb{R}^{N_s}$ that represents state features used by an \textit{intermediate quantity} $\chi$. 
The uncertain inputs enter the model only through the intermediate quantity $\chi:\mathbb{R}^{N_s}\times\Xi\to\mathbb{R}^{N_{\chi}}$, which is evaluated locally and assembled into a field as
\begin{equation}\label{eq:chifield}
  \boldsymbol{\chi}(u,\xi) = \big(\chi(s_1(u),\xi),\ldots,\chi(s_{N_g}(u),\xi)\big)\in\mathbb{R}^{N_g \times N_{\chi}}.
\end{equation}

In our analogy, the state $u$ is the three-dimensional velocity field and the pressure field, the feature map $s_i$ converts $u$ to  $\rm{\overline{S}}$ (the strain rate tensor magnitude), $\chi$ is the local turbulent viscosity $\nu_{\rm t}$ and $\boldsymbol{\chi}$ is the turbulent viscosity field.

\paragraph{Forward model}
The expensive forward model $\mathcal{M}$ is driven by a residual
\begin{equation}\label{eq:rhs}
  \mathcal{R}(u,\xi) = \mathcal{F}\big(u,\boldsymbol{\chi}(u,\xi)\big),
\end{equation}
where $\mathcal{F}:\mathbb{R}^N\times\mathbb{R}^{N_g \times N_{\chi}}\to\mathbb{R}^N$. 

We consider two classes of models $\mathcal{M}$.
\begin{enumerate}
  \item \textbf{Unsteady.} $\mathcal{M}(\xi)=u(\cdot;\xi) \in\mathcal{U}=C([0,T]; \mathbb{R}^N)$ where
  \begin{equation}\label{eq:unsteady}
    \frac{\partial u}{\partial t}=\mathcal{R}(u,\xi),\qquad u(0)=u_0,\qquad t\in[0,T].
  \end{equation}
  \item \textbf{Steady.} $\mathcal{M}(\xi)=u^*(\xi)\in\mathcal{U}=\mathbb{R}^N$ , the steady solution, such that
  \begin{equation}\label{eq:steady}
    \mathcal{R}(u^*(\xi),\xi)=0.
  \end{equation}
\end{enumerate}

In the case of an unsteady problem, the residual is evaluated at every timestep to advance the solution over time. In the analogy introduced above, $\mathcal{R}(u,\xi)$ is the sum of the convective term, the pressure term and the diffusion term (including the closure) of the LES equations. In the case of steady-state problem, the residual is minimized at the steady-state sought by the solver. This distinction between the steady and the unsteady state will be important for the way error bounds are derived for Eq.~\ref{eq:pushforward}.

\paragraph{Applicability}
The intermediate quantity hypothesis is expected to hold when the uncertain inputs are parameters of a model term evaluated using the local system's state. This situation typically arises when one wants to propagate uncertainty coming from the coefficients of a closure model~\cite{edeling2014bayesian,schaefer2017uncertainty}, or the kinetic rate parameters of a chemical source term~\cite{ji2019quantifying,wang2015combustion}. In practice, the method also requires $\chi$ to be cheap to evaluate, since the loss of Eq.~\ref{eq:loss} requires many evaluations of $\chi$. Ideally, $\chi$ should depend on a small number of local features. For very large $N_s$, few forward solves may not cover $\mathcal{S}$ anymore.

\paragraph{Embedding}
An encoder $g:\Xi\to\Xi'\subseteq\mathbb{R}^{d}$, with $d < \dim(\xi)$, and a decoder $g^\dagger:\Xi'\to\Xi$ define the embedded input $\xi'=g(\xi)$ and the reconstructed input $\xi'' = g^\dagger\circ g(\xi)$. The embedded input is distributed according to $p_{\xi'} = g_{\#} p_{\xi}$, which is sampled by passing samples of $p_{\xi}$ through $g$. Uncertainty is propagated through $\mathcal{M}' = \mathcal{M}\circ g^\dagger$ and the approximate QoI distribution is
\begin{equation}\label{eq:reducedpush}
  \mu_q' = (q\circ\mathcal{M}')_\#p_{\xi'} = (q\circ\mathcal{M}\circ g^\dagger\circ g)_\#p_{\xi}.
\end{equation}
For the unsteady and steady models, we denote by $u'' = \mathcal{M}(\xi'')$ the solution obtained with the reconstructed input. The choice of $g^\dagger:\Xi'\to\Xi$  allows one to reconstruct from the embedding samples $\xi''$ with the same dimension as $\xi$, but not with the same value. Thus, the model $\mathcal{M}$ is operated by simply swapping its corresponding $\xi''$ sample to each $\xi$ sample. In other words, the embedding is \textit{non-intrusive}.

\paragraph{Method}

The core of the method consists of strategically constructing $g$ and $g^{\dagger}$.
If $\xi$ contains independent random inputs (as is often the case and is considered in \Cref{sec:experiments}), so no component can be predicted from the other ones. This means that $\dim(\xi)$ cannot be reduced based on $\xi$ alone. A consequence is that \textbf{we will not} construct $g$ and $g^{\dagger}$ by ensuring that $\xi'' \approx \xi$. However, even in presence of independent directions for $\xi$, it is possible to reduce $\dim(\xi)$ without losing information about $\chi$. For example, if $\chi$ depends on $\xi = (\xi_1, \xi_2)$ only through $C_s = \xi_1 + \xi_2$ (\Cref{sec:burgers}), a one-dimensional embedding loses no information about $\chi$: $\xi''$ only needs to preserve $\xi_1 + \xi_2$, not $\xi_1$ and $\xi_2$ individually.

Let $\mathcal{S}\subseteq\mathbb{R}^{N_s}$ be the set of local features for which the embedding must be accurate, and $p_{\mathcal{S}}$ a sampling distribution on $\mathcal{S}$. For the unsteady and steady classes, samples of $p_{\mathcal{S}}$ are local features $s_i(u)$ extracted from states computed with the full model. The encoder and decoder are trained to minimize
\begin{equation}\label{eq:loss}
  \mathcal{L}(g,g^\dagger) = \mathbb{E}_{\xi\sim p_{\xi}}\,\mathbb{E}_{s\sim p_{\mathcal{S}}}\Big[\big\|\chi(s,\xi)-\chi\big(s,(g^\dagger\circ g)(\xi)\big)\big\|^2\Big].
\end{equation}

In practice, $g$ and $g^{\dagger}$ are both neural networks connected by a bottleneck layer of dimension $d$, i.e. the size of the embedding $\dim(\xi')$, and $\mathcal{L}$ is the loss function used to train both neural networks simultaneously.

At this point, it is useful to highlight some unique properties of the method: 
\begin{itemize}
    \item The loss requires evaluations of $\chi$ only, for which there exists an algebraic function. Thus, the loss is physics-informed in the sense of~\cite{raissi2019physics}, but it constrains the embedding rather than the solution.
    \item The loss does not require evaluating a specific QoI, which grants the embedding a QoI-agnostic property. 
    \item Evaluations of $\mathcal{M}$ are only needed to sample representative local features. In the examples discussed in \Cref{sec:experiments}, we show that a single model evaluation is sufficient to collect local feature samples. 
    \item The loss function $\mathcal{L}$ aims at minimizing the norm of $\chi(s,\xi)-\chi\big(s,(g^\dagger\circ g)(\xi)\big)$. Though it may be seen as a classical dimension reduction problem, the presence of $s$ complicates the problem. The embedding needs to be valid for every local feature value visited by the iterative solver. In other terms, $g^\dagger\circ g$ performs dimension reduction over a \textit{function} space. By contrast, active subspace methods \cite{constantine2014active} operate with a scalar-valued function which leads to scalarization strategies when operating with non-scalar-valued functions \cite{jantre2023learning}. 
\end{itemize}

\section{Error bound guarantees}
\label{sec:errorbounds}

In this section, we present results that justify why the method outlined in \Cref{sec:method} allows for approximating Eq.~\ref{eq:pushforward} with the embedding constructed. 
Specifically, this section links the errors made when minimizing Eq.~\ref{eq:loss} to the 1-Wasserstein distance between $\mu_q$ and $\mu_q'$, denoted $W_1(\mu_q,\mu_q')$.  Proofs are given in Appendix~\ref{app:proofs}.

\paragraph{Norms}
On $\mathbb{R}^N$ (states) and $\mathbb{R}^{N_g\times N_\chi}$ (intermediate quantity fields), we define norms through a grid-weighted inner product, i.e. $\langle v,w\rangle_h = \frac{1}{N_g} \sum_{i=1}^{N_g} v_i\cdot w_i$, where $v_i$ is the value of $v$ at grid point $i$ ($v_i\in\mathbb{R}^{N_v}$ for states, $v_i\in\mathbb{R}^{N_\chi}$ for intermediate quantity fields), and its norm $\|\cdot\|_h$. On $\mathbb{R}^{N_\chi}$, $\|\cdot\|$ denotes the Euclidean norm.

\paragraph{Assumptions} 
Let $\mathcal{K}\subseteq\mathbb{R}^N$ be a set of states for the physical system visited by the full model and the reconstructed model. We assume:
\begin{enumerate}
  \item[(A0)] \emph{Finite first moments.} $\mu_q$ and $\mu_q'$ have finite first moments, which makes sure that $W_1$ is defined.
  \item[(A1)] \emph{Residual Lipschitz continuity with respect to the intermediate quantity.} There exists $L_{\mathcal{F}}\ge0$ such that $\|\mathcal{F}(u,c)-\mathcal{F}(u,c')\|_h\le L_{\mathcal{F}}\|c-c'\|_h$ for all $u\in\mathcal{K}$ and $c,c'\in\mathbb{R}^{N_g\times N_\chi}$. We need this assumption to relate errors in the intermediate quantity predicted by the embedding and errors in the residual.
  \item [(A2)] \emph{Residual Lipschitz continuity with respect to the state.} There exists $L_{\mathcal{R}} > 0$ such that $\|\mathcal{R}(u,\xi)-\mathcal{R}(v,\xi)\|_h\le L_{\mathcal{R}}\|u-v\|_h$, $\forall u,v\in\mathcal{K}$ and $\forall \xi \in \Xi $. We need this assumption to relate errors in the residual and errors in the state. 
  \item [(A3)] \emph{Regularity of the residual (only for the steady model).} There exists $\alpha>0$ such that $\langle\mathcal{R}(u,\xi)-\mathcal{R}(v,\xi),u-v\rangle_h\le-\alpha\|u-v\|_h^2$ for all $u,v\in\mathcal{K}$ and $\xi \in \Xi$. We need this assumption so that a small perturbation of the residual changes the steady solution by a proportionally small amount.
   \item[(A4)] \emph{Lipschitz continuity of the QoI.} There exists $L_q>0$ such that $|q(u)-q(v)|\le L_q\|u-v\|_h$ (steady models), or $|q(u)-q(v)|\le L_q\sup_{t\in[0,T]}\|u(t)-v(t)\|_h$, (unsteady models) $\forall u,v$ with values in $\mathcal{K}$. We need this assumption to relate errors about the state to errors about the QoI.
\end{enumerate}

\paragraph{Embedding error}
The embedding error is measured on $\mathcal{K}$ by
\begin{equation}\label{eq:eps}
  \varepsilon(\xi) = \sup_{u\in\mathcal{K}}\big\|\boldsymbol{\chi}(u,\xi)-\boldsymbol{\chi}(u,\xi'')\big\|_h.
\end{equation}

\begin{lemma}[Coupling bound]\label{lem:coupling}
Suppose (A0), then
\begin{equation}\label{eq:coupling}
  W_1(\mu_q,\mu_q') \le \mathbb{E}_{\xi\sim p_\xi}\big[\,|q(\mathcal{M}(\xi))-q(\mathcal{M}(\xi''))|\,\big].
\end{equation}
\end{lemma}

\begin{theorem}[Unsteady models]\label{thm:unsteady}
If (A1) and (A2) hold for the unsteady model of Eq.~\ref{eq:unsteady}, then, $\forall \xi\in\Xi$ and $\forall t\in[0,T]$,
\begin{equation}\label{eq:unsteady_state}
  \|u(t;\xi)-u''(t)\|_h \le L_{\mathcal{F}}\,\varepsilon(\xi)\,\varphi(t),
  \qquad
  \varphi(t)=\big(e^{L_{\mathcal{R}} t}-1\big)/L_{\mathcal{R}},
\end{equation}
If (A0) and (A4) also hold,
\begin{equation}\label{eq:unsteady_w1}
  W_1(\mu_q,\mu_q') \le L_qL_{\mathcal{F}}\,\varphi(T)\,\mathbb{E}_{\xi\sim p_\xi}[\varepsilon(\xi)].
\end{equation}
\end{theorem}

\begin{remark}[Validity horizon time]\label{rem:horizon}
The bound of \cref{thm:unsteady} grows over time, and represents the error accumulation due to the inaccurate embedding. We can guarantee that the embedding is accurate only over a finite horizon time, which depends on how fast perturbations grow under the system dynamics \cite{benettin1980lyapunov,hassanaly2019lyapunov}. 
\end{remark}

\begin{theorem}[Steady models]\label{thm:steady}
Let $u^*=u^*(\xi)$ and $u''^*=u^*(\xi'')$.
If (A1) and (A3) hold for the steady model of Eq.~\ref{eq:steady}, then, $\forall \xi\in\Xi$,
\begin{equation}\label{eq:steady_state}
  \|u^*-u''^*\|_h \le \frac{L_{\mathcal{F}}}{\alpha}\,\varepsilon(\xi).
\end{equation}
If (A0) and (A4) also hold,
\begin{equation}\label{eq:steady_w1}
  W_1(\mu_q,\mu_q') \le \frac{L_qL_{\mathcal{F}}}{\alpha}\,\mathbb{E}_{\xi\sim p_\xi}[\varepsilon(\xi)].
\end{equation}
\end{theorem}

\begin{remark}[Exact embedding]\label{rem:exact}
If $\varepsilon(\xi)=0$, $\forall \xi\in\Xi$, all bounds vanish and $\mu_q'=\mu_q$ for every QoI covered by \cref{thm:unsteady,thm:steady}.
\end{remark}

\begin{corollary}[Training loss and QoI distribution error]\label{cor:loss}
Assume that $s_i(u)\in\mathcal{S}$ for all $u\in\mathcal{K}$ and $i=1,\ldots,N_g$, and define
\begin{equation}\label{eq:loss_inf}
  \mathcal{L}_\infty(g,g^\dagger)=\mathbb{E}_{\xi\sim p_\xi}\Big[\sup_{s\in\mathcal{S}}\big\|\chi(s,\xi)-\chi\big(s,(g^\dagger\circ g)(\xi)\big)\big\|^2\Big].
\end{equation}
Under the assumptions of \cref{thm:unsteady} for the unsteady model (resp.\ \cref{thm:steady} for the steady model),
\begin{equation}\label{eq:w1_loss}
  W_1(\mu_q,\mu_q')\le C\sqrt{\mathcal{L}_\infty(g,g^\dagger)},
\end{equation}
with $C=L_qL_{\mathcal{F}}\,\varphi(T)$ for the unsteady model (resp.\ $C=L_qL_{\mathcal{F}}/\alpha$ for the steady model).
\end{corollary}

\begin{remark}[Minimizing $\mathcal{L}$ instead of $\mathcal{L}_\infty$]\label{rem:loss}
\Cref{cor:loss} suggests training the embedding by minimizing $\mathcal{L}_\infty$. However, $\mathcal{L}_\infty$ is non-smooth, and when using it, each gradient step would only inform the worst local feature. Though there exist approaches that minimize $\mathcal{L}_{\infty}$ losses using adversarial training schemes~\cite{wang2022}, we leave for future work investigations around the efficacy of $\mathcal{L}_{\infty}$ losses. Here, we use $\mathcal{L}$ as a proxy to minimize $\mathcal{L}_{\infty}$. Intuitively, this approach is justified because $g$ and $g^\dagger$ act on $\xi$ only, and the dependence on $s$ enters through the algebraic form of $\chi$, which is smooth with respect to $s$. Hence, the embedding error is unlikely to concentrate on a small set of features without increasing $\mathcal{L}$ as a whole. In \Cref{sec:experiments}, we show empirically that $\mathcal{L}$ is indeed appropriate. 
\end{remark}

\section{Experiments}
\label{sec:experiments}

In this section, we conduct numerical experiments to evaluate the efficacy of the NUE approach in steady and unsteady systems. In particular, the objective of this section is to evaluate a) how data-efficient is the current approach; b) whether minimizing $\mathcal{L}$ instead of $\mathcal{L_{\infty}}$ is a reasonable strategy; c) whether the embedding is QoI-agnostic.

\paragraph{Local feature samples} In all the examples, the samples used from $p_{\mathcal{S}}$ are the local features obtained from $N_{\rm feat}\in\{1,5,10,50\}$ full-model solves, at independent draws of $\xi$. The test loss uses the same $N_{\rm feat}$ elements as the train set and is used for early stopping and hyperparameter optimization. Therefore, $N_{\rm feat}$ is the total number of full model solves needed to construct the embedding.

\paragraph{Training} We define $g$ and $g^{\dagger}$ as fully connected neural network with $\operatorname{tanh}$ activations. Specifically, the encoder $g$ contains $n_h$ hidden layers of decreasing width $n_0, n_0/2, ..., n_0/2^{n_h-1}$. The decoder $g^{\dagger}$ mirrors the encoder architecture. $g$ and $g^{\dagger}$ are connected via a bottleneck layer of size $d$. The inputs $\xi$ are standardized with the moments of $p_{\xi}$. The neural networks are trained with $10^4$ Adamax steps \cite{kingma2014adam} followed by $10^3$ LBFGS steps, consistent with other physics-informed training approaches \cite{shin2020convergence,karniadakis2021physics,hassanaly2024pinn}. The Adamax learning rate $\eta_0$ follows an exponential decay schedule over epochs and reaches $\eta_0/100$ at the end of the Adamax epochs. The architecture ($n_0$ and $n_h$), learning rate ($\eta_0$) and batch sizes for the features $B_s$ and stochastic variables $B_\xi$ are selected with 50 trials of hyperparameter search via Bayesian optimization. For the LBFGS stage, a fixed batch of 256 $\xi$ values and at most 2000 $s$ values are used. The hyperparameter search is conducted separately for each $N_{\rm feat}$ value. The search space for the hyperparameters is given by \Cref{tab:hpo}.

\begin{table}[htbp]
\centering
\caption{Hyperparameter search space}
\label{tab:hpo}
\begin{tabular}{lll}
\hline
Hyperparameter & Symbol & Search space \\
\hline
Width of the first hidden layer & $n_0$ & $\{32, 64, 128, 256\}$ \\
Number of hidden layers & $n_h$ & $\{2, 3, 4\}$ \\
Initial learning rate & $\eta_0$ & $[2\times 10^{-4},\, 5\times 10^{-3}]$, log-uniform \\
Feature batch size & $B_s$ & $\{128, 256, 512\}$ \\
Stochastic batch size & $B_\xi$ & $\{128, 256, 512\}$ \\
\hline
\end{tabular}
\end{table}

\paragraph{Uncertainty propagation} Two independent ensembles $\{\xi_A^{(j)}\}_{j=1}^{n_\xi}$ and $\{\xi_B^{(j)}\}_{j=1}^{n_\xi}$ are drawn from $p_\xi$, with $n_\xi=200$, and propagated through the full model. The embedding is tested by propagating the reconstructed samples $\xi_A^{(j)\prime\prime}=g^\dagger\circ g\big(\xi_A^{(j)}\big)$. For each QoI, $W_1(\mu_q,\mu_q')$ is computed between the full-model samples of ensemble B and the reconstructed samples of ensemble A. The  $W_1(\mu_q, \mu_q')$ error is compared to a \textit{noise floor} baseline that is the distance between the samples from the full model on ensembles A and B, and is compared to a \textit{collapsed} estimate that approximates $\mu_q$ with a Dirac distribution obtained from a forward run at $\overline{\xi}$ set at the mean from the A and B samples. The noise floor gives a lowest achievable value of $W_1(\mu_q, \mu_q')$; the collapsed is a practical upper bound of $W_1(\mu_q, \mu_q')$. 


\subsection{Lorenz 63 system with closure term}
\label{sec:l63}

The first system considered is a Lorenz 63 system \cite{lorenz63}, an unsteady and chaotic dynamical system. The system is augmented with a closure term, $\chi$, in the second state variable equation as :
\begin{equation}\label{eq:l63}
  \frac{dx}{dt} = 10\,(y-x),\qquad
  \frac{dy}{dt} = x\,(28-z) - y + \chi(s,\xi),\qquad
  \frac{dz}{dt} = x y - \frac{8}{3}\, z,
\end{equation}

\noindent with $u(t=0) = (1,1,1)$ and $t \in [0, 15]$. For the closure term, we choose $s=y$, and the uncertain parameters are $\xi = (\xi_1, \xi_2)$, where $\xi_1 \sim \mathcal{U}(0, 0.25)$ and $\xi_2 \sim \mathcal{U}(0, 0.25)$, and $\xi_1$ and $\xi_2$ are independent. We consider two variants of the closure term which are named $\chi$ because they are the intermediate quantity
\begin{equation}\label{eq:l63_closure}
  \chi(s,\xi) = (\xi_1+\xi_2)\, s \quad \text{(linear)},
  \qquad
  \chi(s,\xi) = \xi_1\xi_2\, s \quad \text{(non-linear)}.
\end{equation}

\begin{figure}[htbp]
  \centering
  \includegraphics[width=0.5\textwidth]{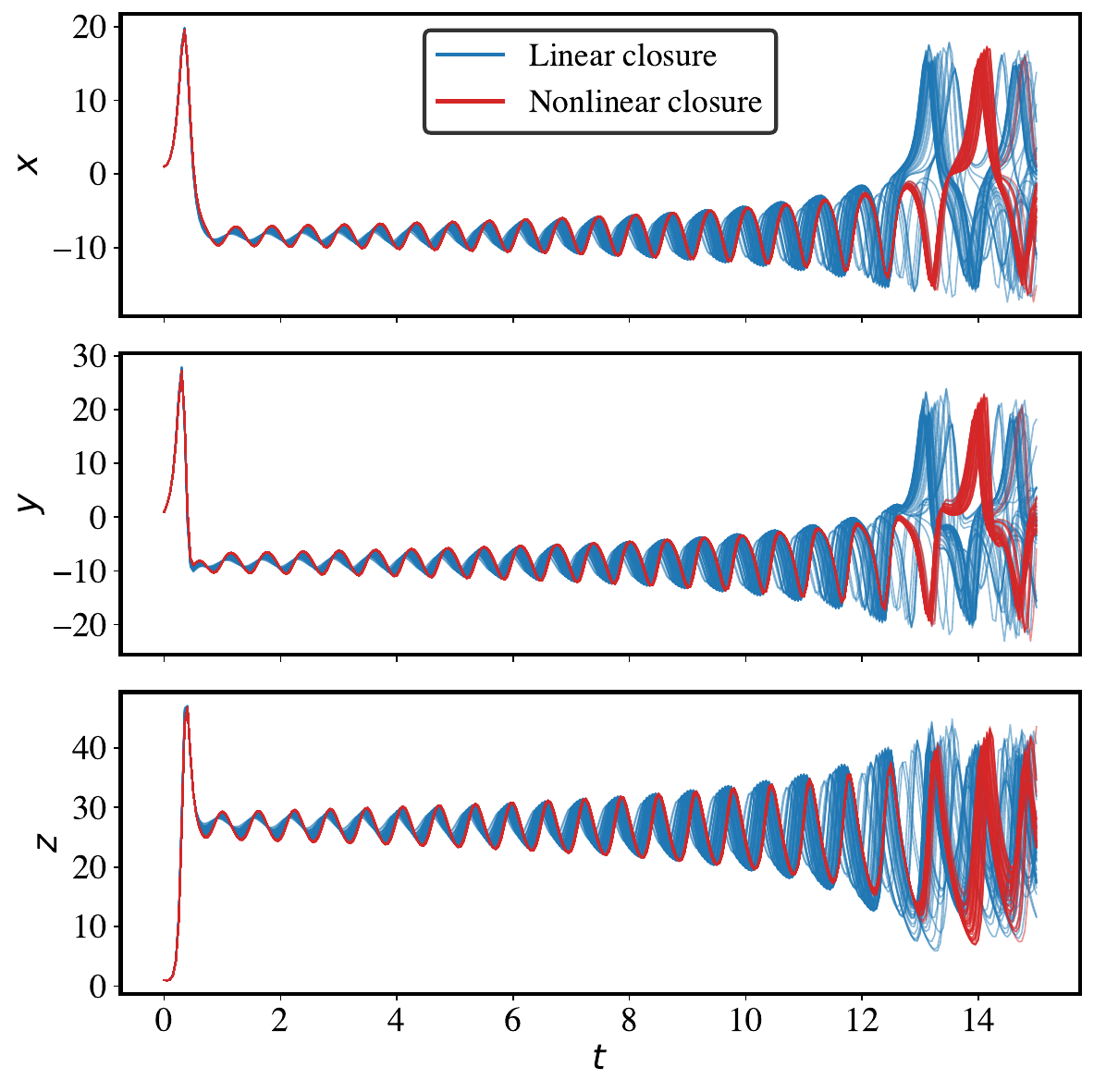}
  \caption{Random trajectory samples for the Lorenz 63 system with linear (\mythickline{blue}) and non-linear (\mythickline{red}) closure (Eq.~\ref{eq:l63_closure}).}
  \label{fig:l63_ensemble}
\end{figure}

In this case, $N_g=1$ and local features are values of $y$ along the trajectory. Each trajectory is integrated over time using the SUNDIALS library \cite{hindmarsh2005sundials,randall2024sksundae}, and the data is discretized with $\Delta t=0.05$. Figure~\ref{fig:l63_ensemble} shows random samples of trajectories for the linear and the non-linear closure. Though initially trajectories are correlated with one another, by the end of the time interval, the trajectories visibly decorrelate. The modified Lorenz 63 system also retains the classical dynamical features expected from the unmodified Lorenz 63 system. 

\begin{figure}[htbp]
  \centering
  \includegraphics[width=0.4\textwidth]{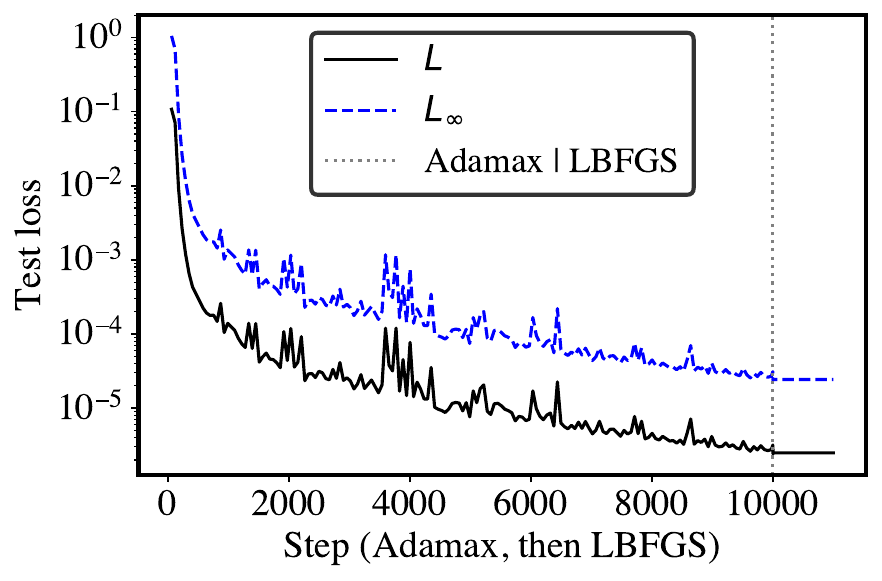}
  \includegraphics[width=0.4\textwidth]{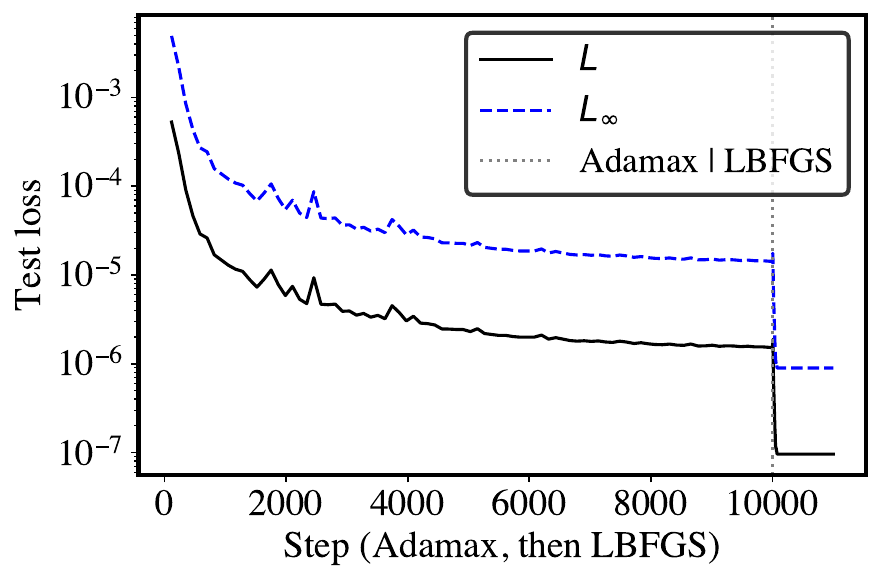}
  \caption{Test losses $\mathcal{L}$ (\mythickline{black}) and $\mathcal{L}_\infty$ (\mythickdashedline{blue}) during the training of the embedding for the Lorenz 63 system, with $N_{\rm feat}=50$. Left: linear closure. Right: non-linear closure.}
\label{fig:testloss_l63}
\end{figure}

We look for an embedding of dimension $d=1$ since we constructed the problem such that the effect of the uncertain parameter was limited to $\xi_1+\xi_2$ (linear case) or $\xi_1\xi_2$ (non-linear case). The QoIs are the state variables at different times $x(\tau)$, $y(\tau)$ and $z(\tau)$, for $\tau \in \{1, 2, 5, 10, 15\}$. The embedding test loss is shown in Fig.~\ref{fig:testloss_l63} with the evolution of the $\mathcal{L}$ loss, along with the $\mathcal{L_{\infty}}$ loss, for $N_{\rm feat}=50$. The same behavior can be observed for all the  $N_{\rm feat}$ values and is not repeated for the sake of concision. It is clear that although the embedding is only trained to minimize  $\mathcal{L}$, $\mathcal{L_{\infty}}$ closely follows the reduction of the $\mathcal{L}$ loss. This suggests that minimizing $\mathcal{L}$ as a proxy for $\mathcal{L_{\infty}}$ is a reasonable choice. 

\begin{figure}[htbp]
  \centering
  \subfloat[Linear closure]{\label{fig:corner_l63_lin}\includegraphics[width=0.4\textwidth]{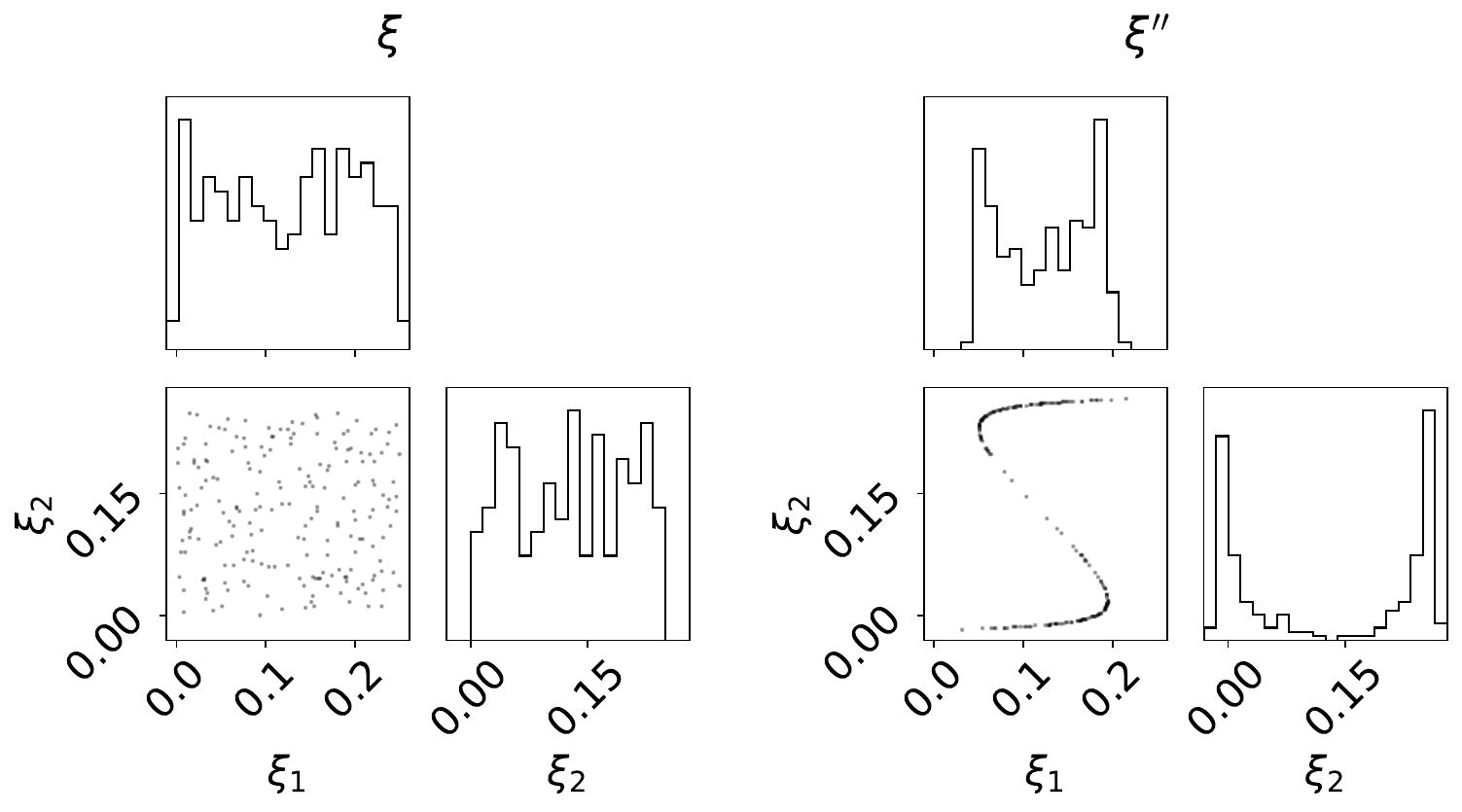}}
  \subfloat[Non-linear closure]{\label{fig:corner_l63_nl}\includegraphics[width=0.4\textwidth]{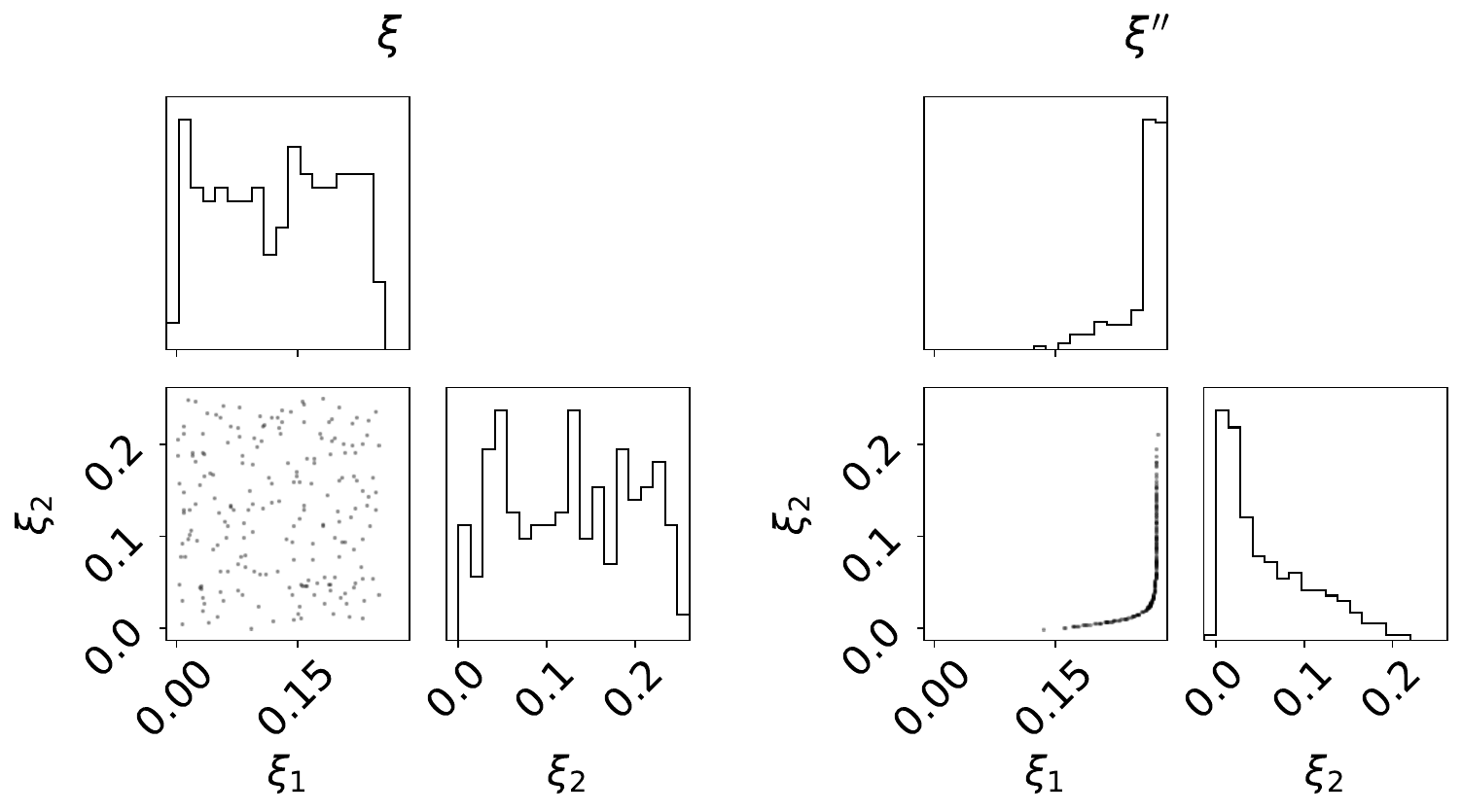}}
  \caption{Distributions of the original inputs $\xi$ and reconstructed inputs $\xi''$ for the Lorenz 63 system, with $d=1$ and $N_{\rm feat}=1$.}
\label{fig:corner_l63}
\end{figure}

The original $p_{\xi}$ and reconstructed $p_{\xi''}$ input PDFs obtained with $N_{\rm feat}=1$ are shown in Fig.~\ref{fig:corner_l63}.  The 1D embedding is immediately apparent in the joint PDF plot (bottom left scatter plot): the 2D structure of the PDF is collapsed into a 1D curve. As for Fig.~\ref{fig:testloss_l63}, similar observations can be obtained with different $N_{\rm feat}$ values and are not repeated for the sake of concision.

\begin{figure}[htbp]
  \centering
  \subfloat[Linear closure]{\label{fig:pdfl63_lin}%
    \begin{minipage}{0.45\textwidth}
      \centering
      \includegraphics[width=\linewidth]{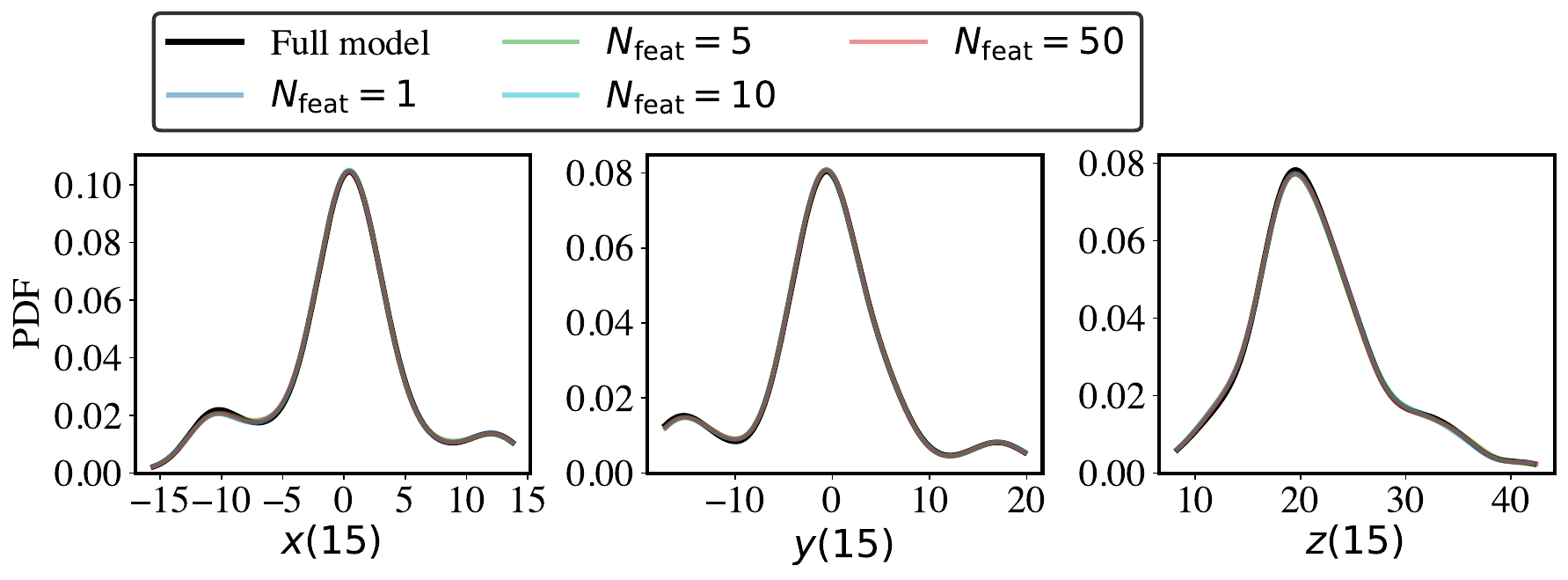}\\
      \includegraphics[width=\linewidth]{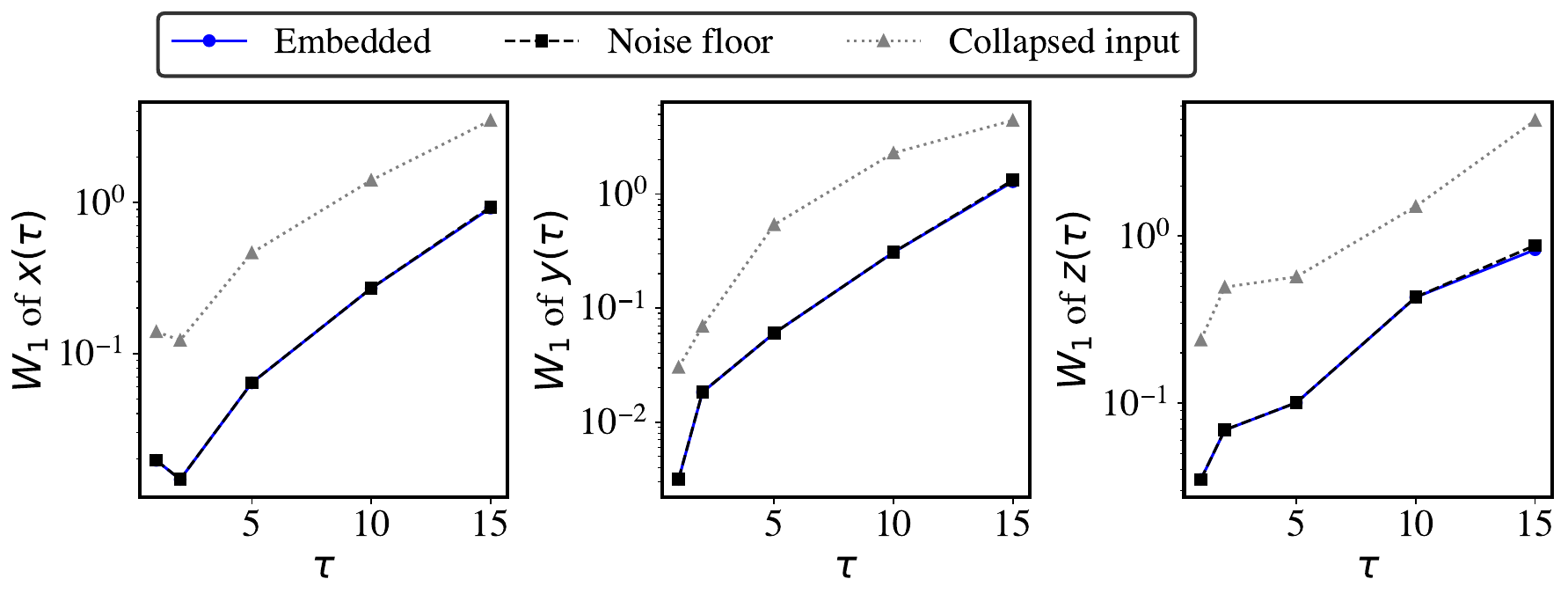}
    \end{minipage}}
  \hfill
  \subfloat[Non-linear closure]{\label{fig:pdfl63_nl}%
    \begin{minipage}{0.45\textwidth}
      \centering
      \includegraphics[width=\linewidth]{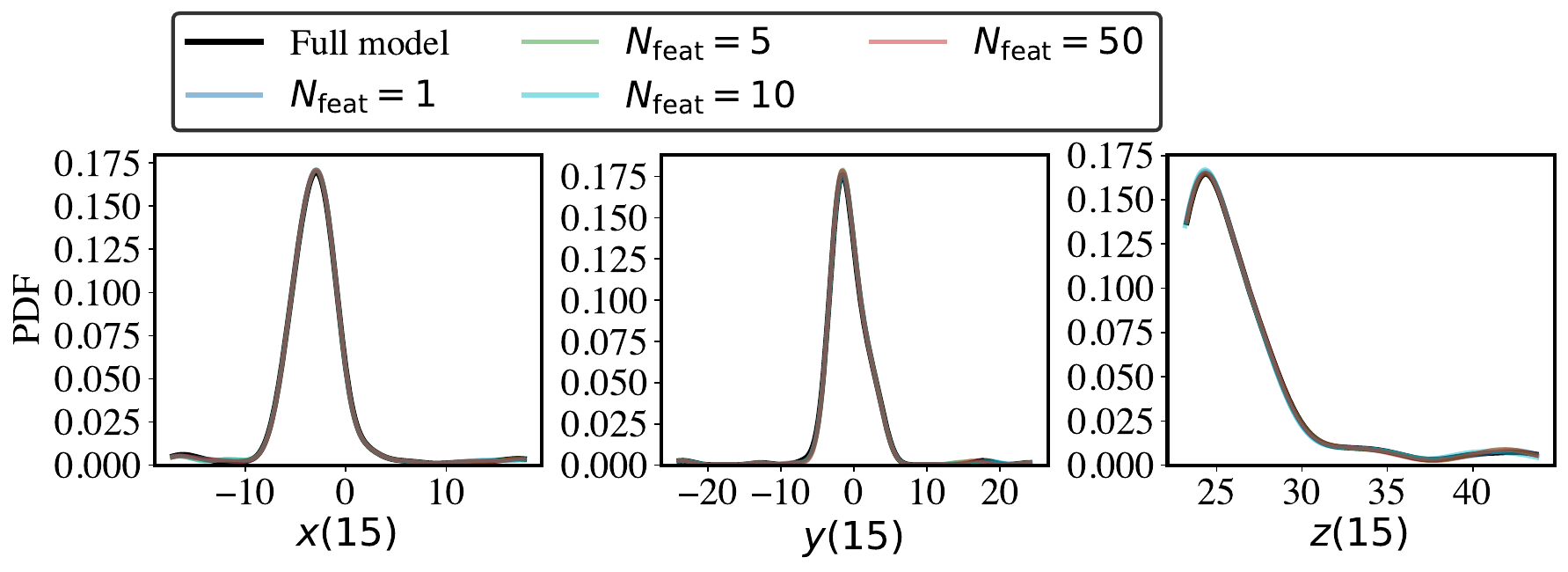}\\
      \includegraphics[width=\linewidth]{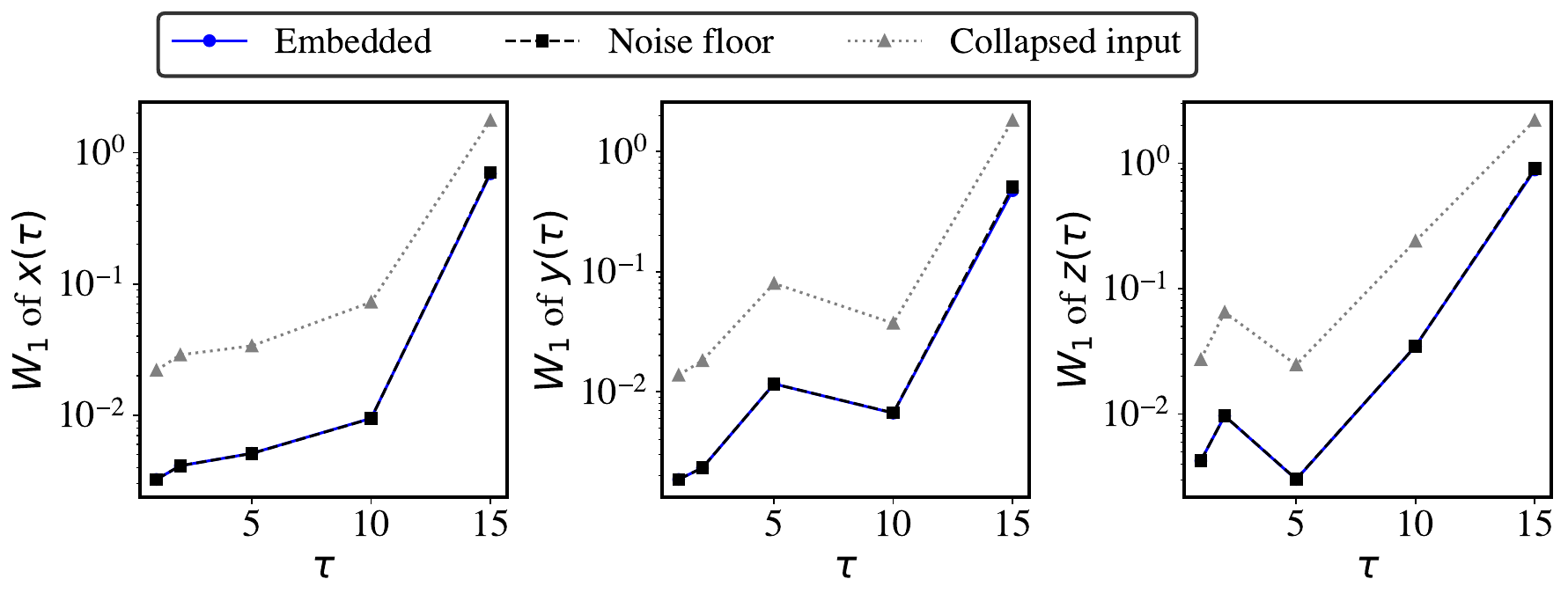}
    \end{minipage}}
  \caption{Uncertainty propagation for the Lorenz 63 system. Top: PDFs of $x(15)$, $y(15)$ and $z(15)$ obtained with the full model and with the embedding for $N_{\rm feat}\in\{1,5,10,50\}$. All lines are close to one another. Bottom: $W_1(\mu_q,\mu_q')$ as a function of $\tau$ for the embedding ($N_{\rm feat}=1$), the noise floor and the collapsed cases. The noise floor and the embedded lines are close to one another.}
  \label{fig:pdfl63}
\end{figure}

Finally, the propagated PDFs and PDF errors are shown in Fig.~\ref{fig:pdfl63}. From the top plots, it is clear that the propagated PDFs are equally accurate irrespective of the $N_{\rm feat}$ values. This is an important finding about the data efficiency of the method. Only one forward solve is sufficient to create the embedding. Another important finding is that the same embedding does apply to all QoIs (we only show the QoIs at $\tau=15$, where the embedding is the most inaccurate). On the bottom plots, we show the evolution of the $W_1(\mu_q,\mu_q')$ for the embedding, the noise floor and the collapsed cases. In general $W_1(\mu_q,\mu_q')$ increases over time, but increases at the same rate as the noise floor error. This means that the rate of increase of $W_1(\mu_q,\mu_q')$ is only driven by statistical sampling, rather than the embedding error. Thus, this result does not validate that $W_1(\mu_q,\mu_q')$ monotonically increase over time because of non-zero $\mathcal{L}_{\infty}$ error, and it could be that Eq.~\ref{eq:w1_loss} is overly conservative for time-dependent systems.

\subsection{Steady Burgers equation with a closure term}
\label{sec:burgers}

\begin{figure}[htbp]
  \centering
  \includegraphics[width=0.5\textwidth]{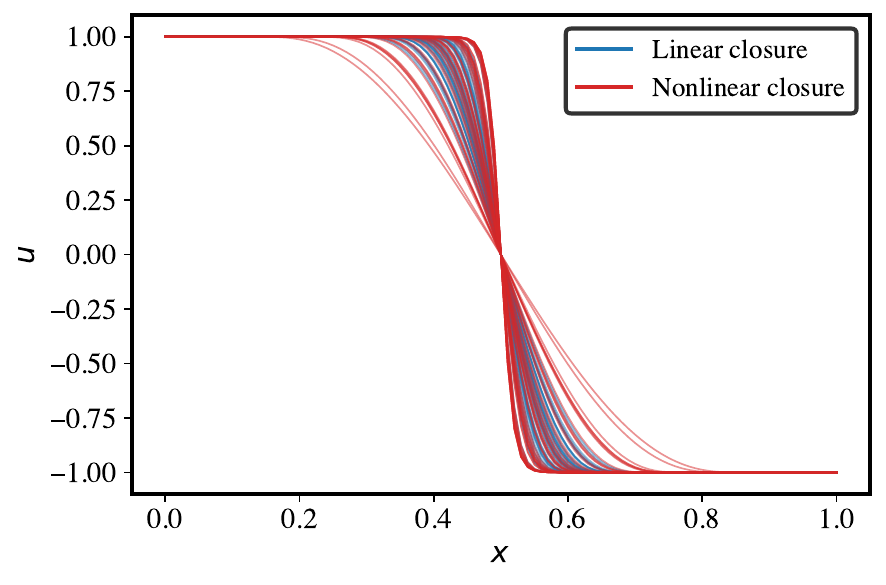}
  \caption{Random steady solution samples of the Burgers equation with Smagorinsky closure for the linear (\mythickline{blue}) and non-linear (\mythickline{red}) closure $C_s(\xi)$.}
  \label{fig:burgers_ensemble}
\end{figure}

The second system we consider is the 1D viscous Burgers equation over $x\in[0,1]$
\begin{equation}\label{eq:burgers}
  u\,\frac{du}{dx} = \frac{d}{dx}\left[\big(\nu + \chi(s,\xi)\big)\frac{du}{dx}\right],
  \qquad u(0)=1,\quad u(1)=-1,
\end{equation}
where $\nu = 0.01$, and $\chi$ is a Smagorinsky turbulent viscosity \cite{smagorinsky1963general} given by 
\begin{equation}\label{eq:burgers_closure}
\begin{aligned}
  &\chi(s,\xi) = \big(C_s(\xi)\,\Delta x\big)^2\,|s|, \qquad s = \frac{du}{dx},\\
  &C_s(\xi) = \xi_1+\xi_2 \ \text{(linear)}, \qquad C_s(\xi) = \xi_1\xi_2 \ \text{(non-linear)}.
\end{aligned}
\end{equation}

where $\xi=(\xi_1, \xi_2)$, $\xi_1 \sim \mathcal{U}(0,4)$, $\xi_2\sim \mathcal{U}(0,4)$ are independent random variables (as in \Cref{sec:l63}). The initial solution guess for the non-linear solve is a linear solution connecting $u(0)$ and $u(1)$. We discretize the solution with $\Delta x = 0.01$, and use central difference for the spatial gradients. The boundary conditions that we chose produce a stationary shock at the center of the domain, and Fig.~\ref{fig:burgers_ensemble} shows random solution samples for the linear and the non-linear cases.

The QoI are the maximum slope of the shock $\operatorname{max}_x \left| \frac{du}{dx} \right|$; and the shock width, defined as the distance between $u=-0.5$ and $u=0.5$. We seek a 1D uncertainty embedding ($d=1$) for the same reasons as in the Lorenz 63 system. The intermediate quantities are again the closure terms.

\begin{figure}[htbp]
  \centering
  \includegraphics[width=0.4\textwidth]{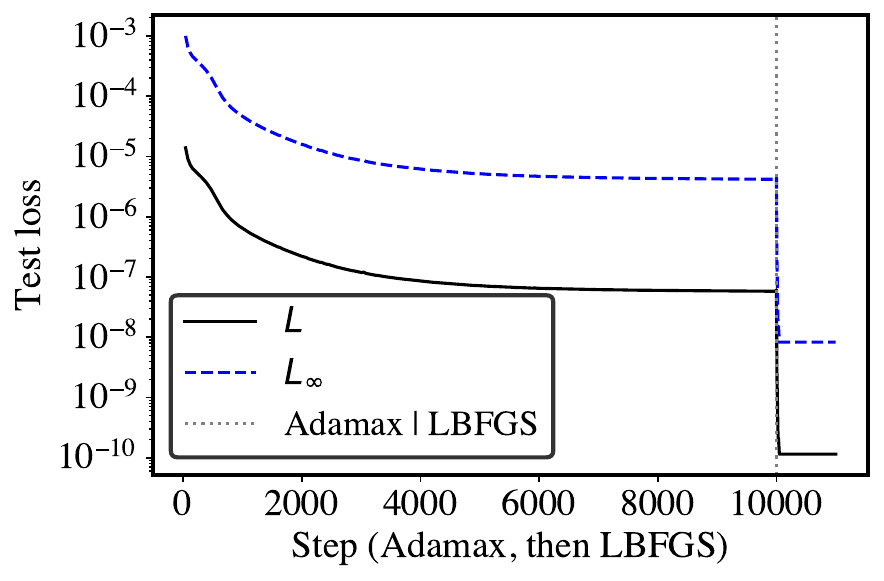}
  \includegraphics[width=0.4\textwidth]{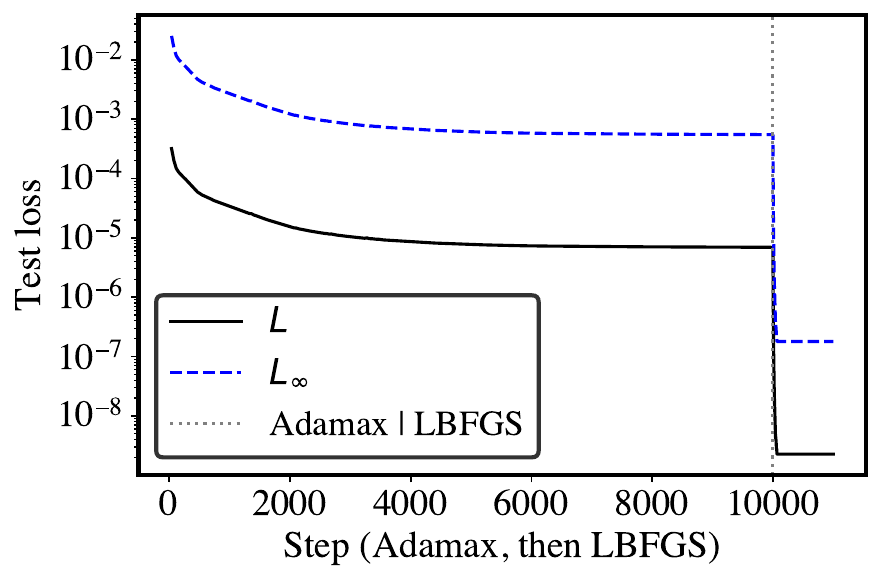}
  \caption{Test losses $\mathcal{L}$ (\mythickline{black}) and $\mathcal{L}_\infty$ (\mythickdashedline{blue}) during the training of the embedding for the Burgers system, with $N_{\rm feat}=50$. Left: linear closure. Right: non-linear closure.}
  \label{fig:testloss_burgers}
\end{figure}

The convergence of $\mathcal{L}$ and $\mathcal{L_{\infty}}$ is shown for the case $N_{\rm feat}=50$ in Fig.~\ref{fig:testloss_burgers}. Similar to the Lorenz 63 case, it can be observed that $\mathcal{L}$ is a reasonable proxy for minimizing $\mathcal{L_{\infty}}$. The same observation applies when training with other $N_{\rm feat}$ values, which are not shown for the sake of concision.

\begin{figure}[htbp]
  \centering
  \subfloat[Linear closure]{\label{fig:corner_burgers_lin}\includegraphics[width=0.4\textwidth]{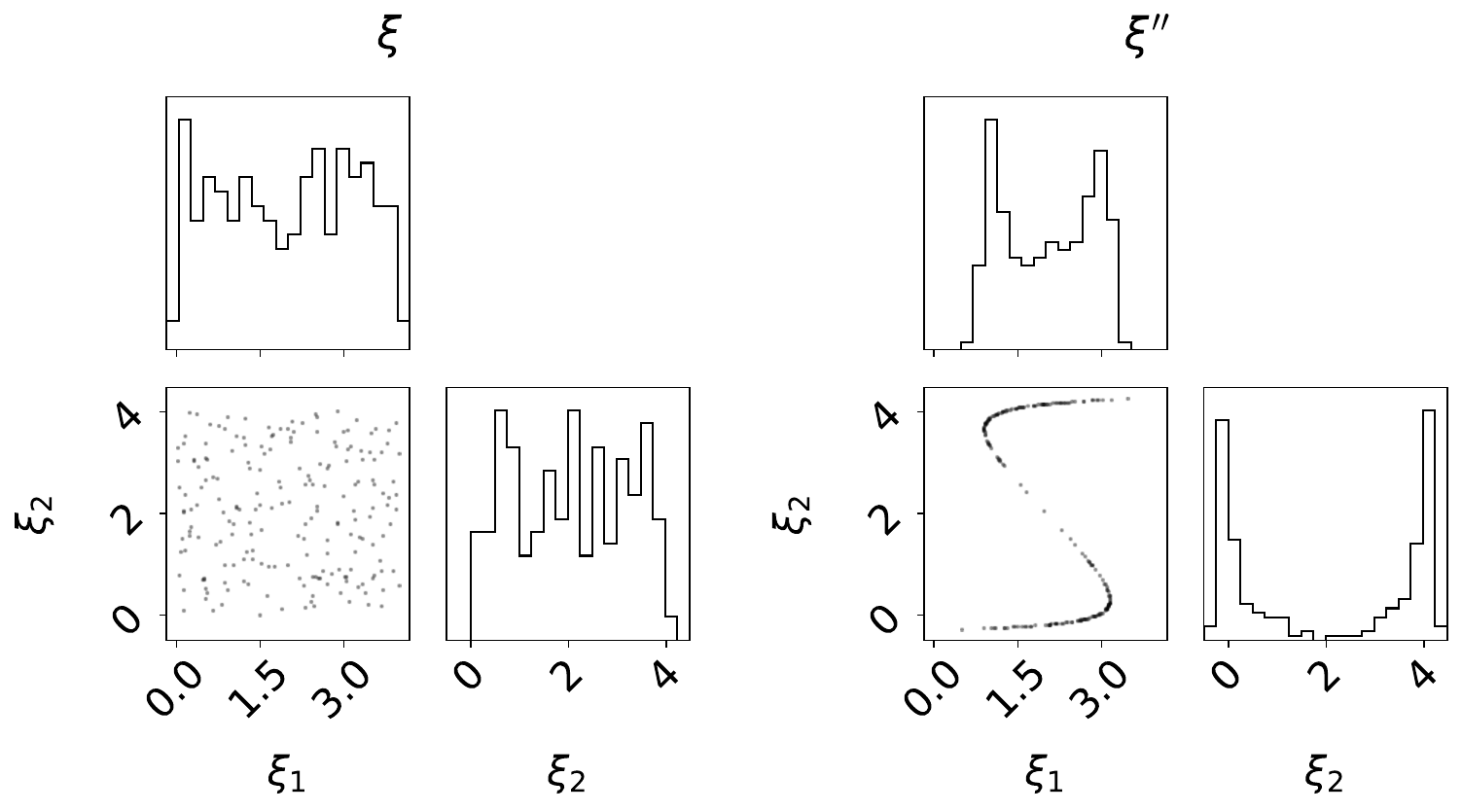}}
  \subfloat[Non-linear closure]{\label{fig:corner_burgers_nl}\includegraphics[width=0.4\textwidth]{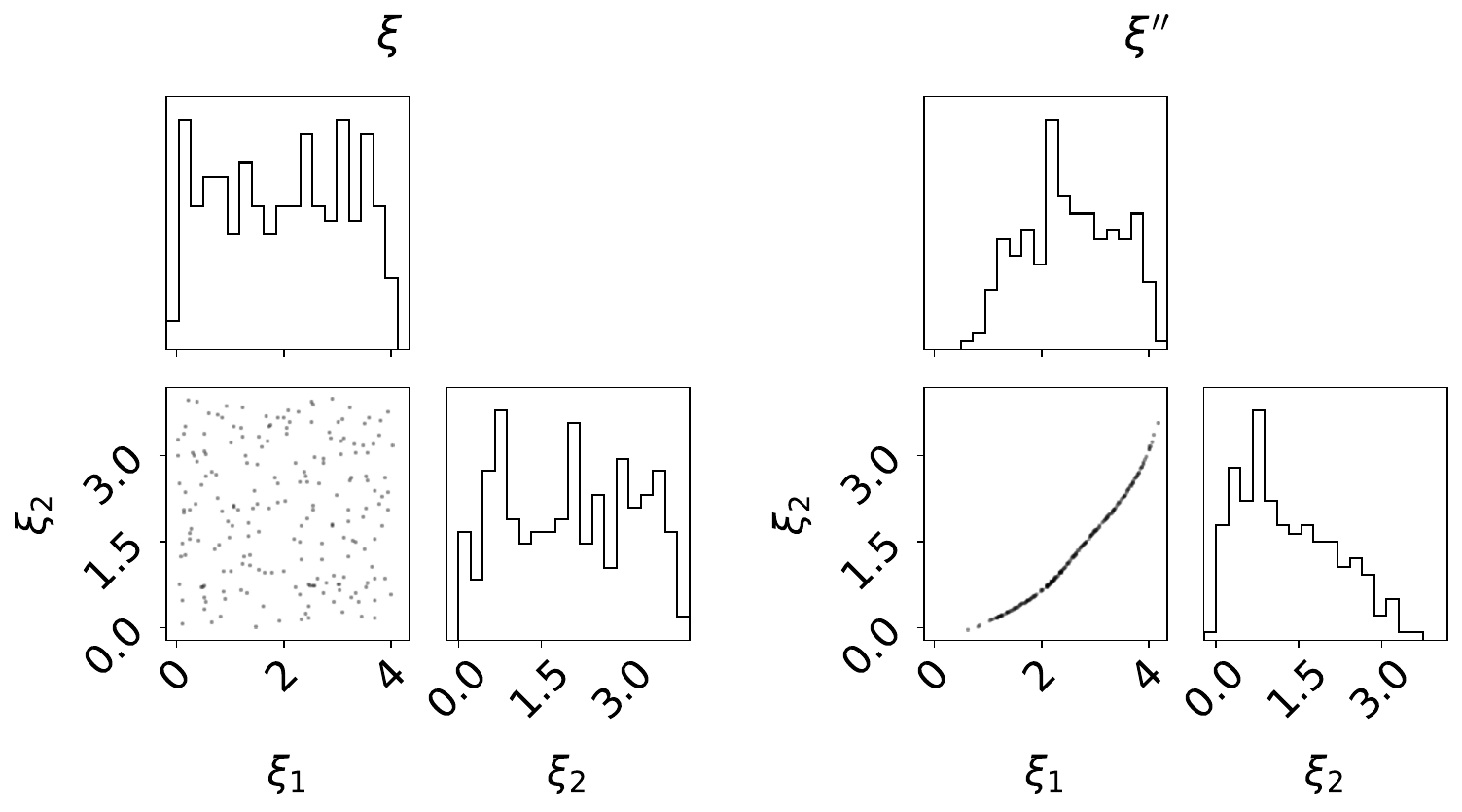}}
  \caption{Distributions of the original inputs $\xi$ and reconstructed inputs $\xi''$ for the Burgers system, with $d=1$ and $N_{\rm feat}=1$.}
\label{fig:corner_burgers}
\end{figure}

The original $\xi$ and reconstructed input $\xi''$ PDFs are shown in Fig.~\ref{fig:corner_burgers} and show similar findings as in the Lorenz 63 case. The joint distribution of $\xi''$ variables exhibit a clear 1-dimensional structure inherited from the 1-dimensional embedding of the original 2-dimensional distribution.

\begin{figure}[htbp]
  \centering
  \includegraphics[width=0.4\textwidth]{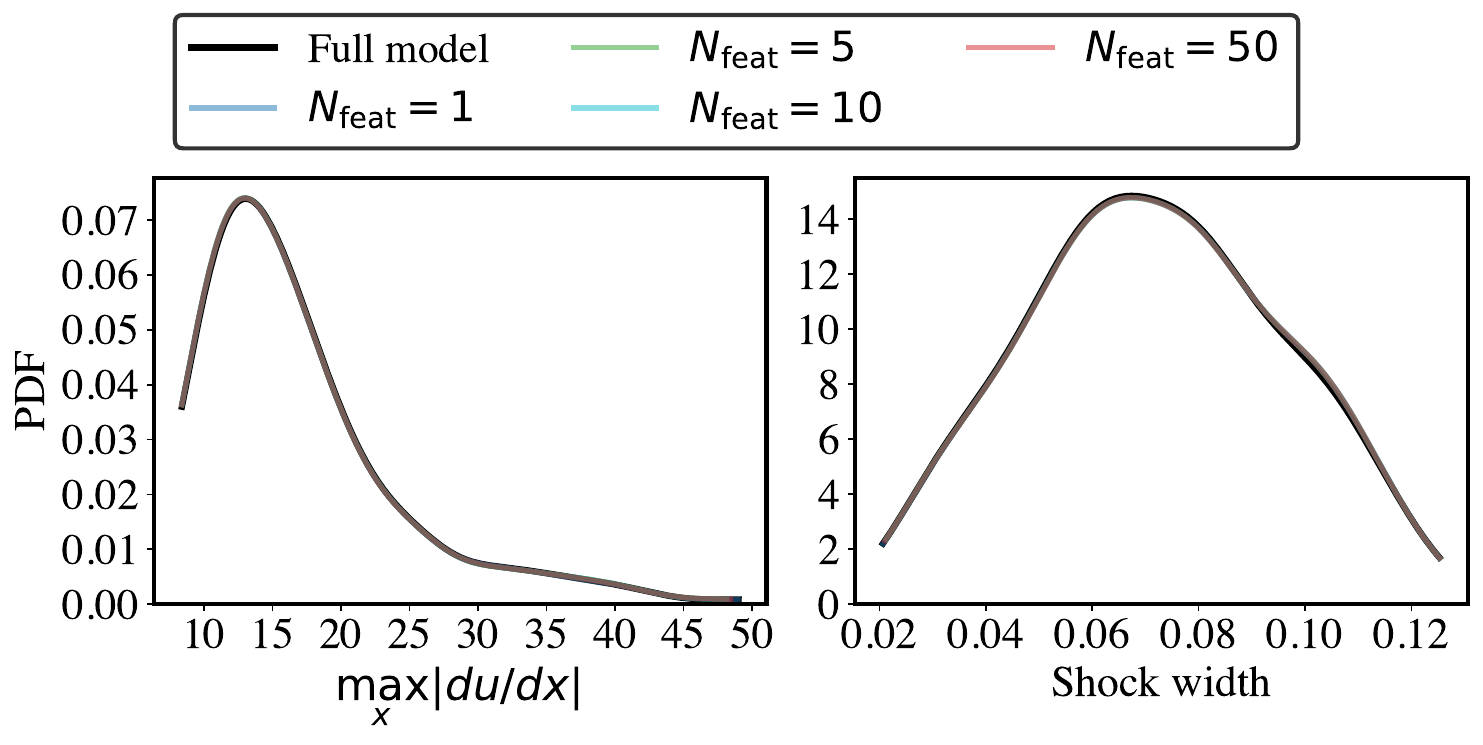}
  \includegraphics[width=0.4\textwidth]{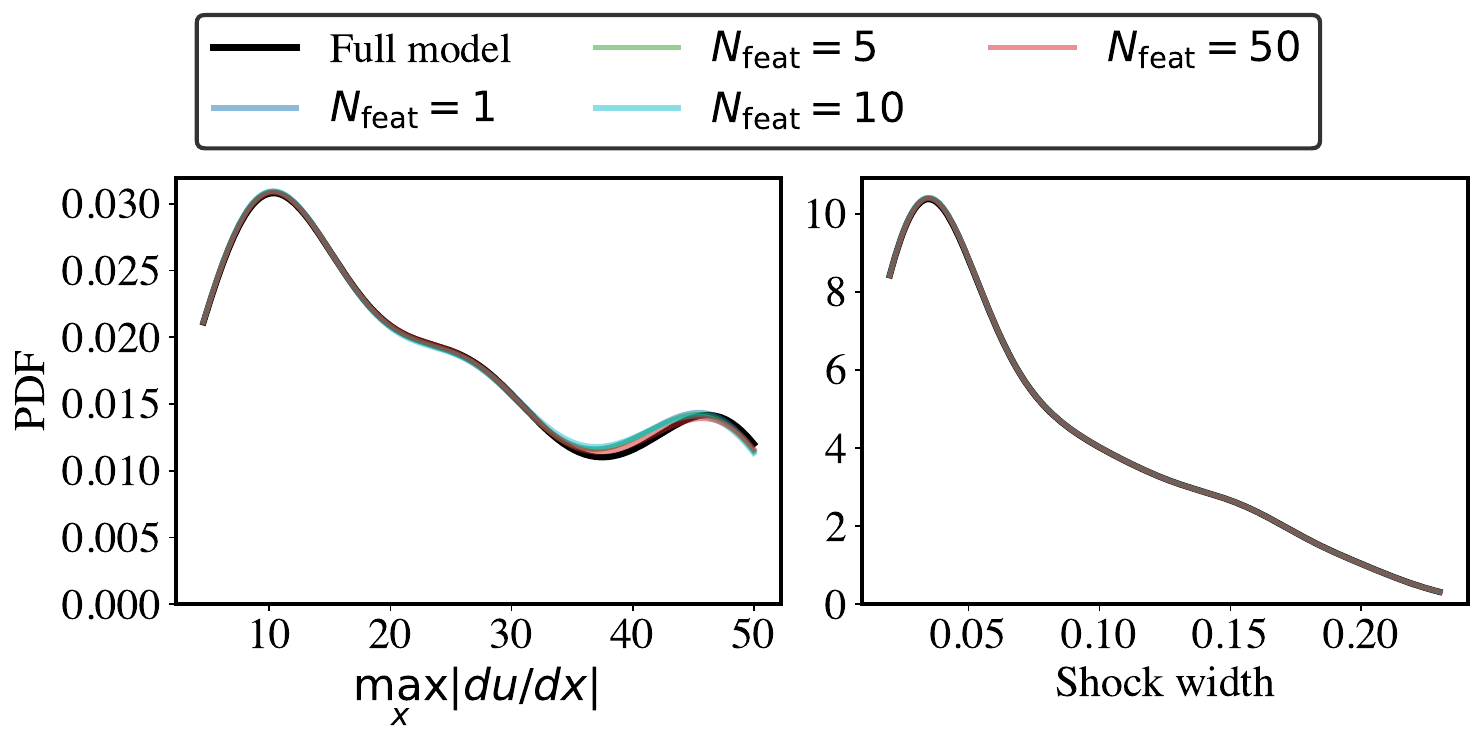}
  \caption{PDFs of the maximum shock slope and of the shock width obtained with the full model and with the embedding ($d=1$) for $N_{\rm feat}\in\{1,5,10,50\}$. Left: linear closure. Right: non-linear closure.}
  \label{fig:pdfburgers}
\end{figure}

Finally, Fig.~\ref{fig:pdfburgers} shows that the embedding allows to capture the uncertainty about both QoIs considered at steady state. Again, accurate approximation of the QoI PDF can be obtained irrespective of $N_{\rm feat}$, which confirms that a single forward solve is sufficient to construct the embedding.

\subsection{Turbulent channel flow with Spalart--Allmaras model}
\label{sec:sa}
The third system that we consider is a fully developed 1D turbulent channel flow that uses a Spalart--Allmaras (SA) turbulence model \cite{spalart1992one}. In a steady fully developed flow, the state variables only depend on the wall-normal coordinate, and the wall-normal velocity is zero. The spatial domain considered is therefore the wall-normal direction only, with a channel half-width $\delta$, and friction velocity $u_{\tau}$. The residual is written in non-dimensional form with $y^*=y/\delta$, $y^+ = y^* \mathrm{Re}_\tau$,  $U^+=U/u_\tau$, $\tilde{\nu}^*=\tilde{\nu}/(u_\tau\delta)$, at a friction Reynolds number $\mathrm{Re}_\tau = u_\tau\delta/\nu = 5200$. The state $u$ is defined as two 1D fields $u=(U^+,\tilde{\nu}^*)$ and at steady-state, it satisfies
\begin{align}
  0 &= 1 + \frac{d}{dy^*}\left[\left(\frac{1}{\mathrm{Re}_\tau} + \nu_t^*\right)\frac{dU^+}{dy^*}\right], \label{eq:sa_momentum}\\
  0 &= \underbrace{c_{b1}\tilde{S}^*\tilde{\nu}^* - c_{w1} f_w \left(\frac{\tilde{\nu}^*}{y^*}\right)^2 + \frac{1}{\sigma}\left[\left(\frac{1}{\mathrm{Re}_\tau}+\tilde{\nu}^*\right)\frac{d^2\tilde{\nu}^*}{dy^{*2}} + (1+c_{b2})\left(\frac{d\tilde{\nu}^*}{dy^*}\right)^2\right]}_{\chi(s,\xi)}, \label{eq:sa_nutilde}
\end{align}

where $U^+=0,\ \tilde{\nu}^*=0$ at $y^*=0$ (boundary condition at the wall), $dU^+/dy^*=0,\ d\tilde{\nu}^*/dy^*=0$ at $y^*=1$ (boundary condition at the channel centerline). The residuals are defined on the half channel $y^*\in[0,1]$, $\nu_t^* = \tilde{\nu}^* f_{v1}$ is the turbulent viscosity, and
\begin{equation}\label{eq:sa_functions}
\begin{gathered}
  \zeta = \mathrm{Re}_\tau\,\tilde{\nu}^*,\quad
  f_{v1} = \frac{\zeta^3}{\zeta^3+c_{v1}^3},\quad
  f_{v2} = 1-\frac{\zeta}{1+\zeta f_{v1}},\quad
  \tilde{S}^* = \left|\frac{dU^+}{dy^*}\right| + \frac{\tilde{\nu}^*}{\kappa^2 y^{*2}}\, f_{v2},\\
  r = \frac{\tilde{\nu}^*}{\tilde{S}^*\kappa^2 y^{*2}},\quad
  g_w = r + c_{w2}\,(r^6-r),\quad
  f_w = g_w\left[\frac{1+c_{w3}^6}{g_w^6+c_{w3}^6}\right]^{1/6},\quad
  c_{w1} = \frac{c_{b1}}{\kappa^2} + \frac{1+c_{b2}}{\sigma},
\end{gathered}
\end{equation}

where $\kappa=0.41$ and $c_{v1}=7.1$ are held fixed. The stochastic inputs are $\xi = (\sigma, c_{b1}, c_{b2}, c_{w2}, \allowbreak c_{w3})$, and $c_{w1}$ depends on $\xi$ through \cref{eq:sa_functions}. There are three important complications compared to \Cref{sec:burgers}:
\begin{enumerate}  
    \item The intermediate quantity is the entire right-hand side of the  $\tilde{\nu}^*$ residual,
    \item The feature space is multi-dimensional $s = \left(\frac{dU^+}{dy^*},\ \tilde{\nu}^*,\ y^*,\ \frac{d\tilde{\nu}^*}{dy^*},\ \frac{d^2\tilde{\nu}^*}{dy^{*2}}\right)\in\mathbb{R}^5$,
    \item $p_{\xi}$ is a posterior distribution obtained by Bayesian calibration against a direct numerical simulation \cite{lee2015direct} and $p_{\xi}$ is represented by MCMC samples.
\end{enumerate} 

\begin{figure}[htbp]
  \centering
  \includegraphics[width=0.7\textwidth]{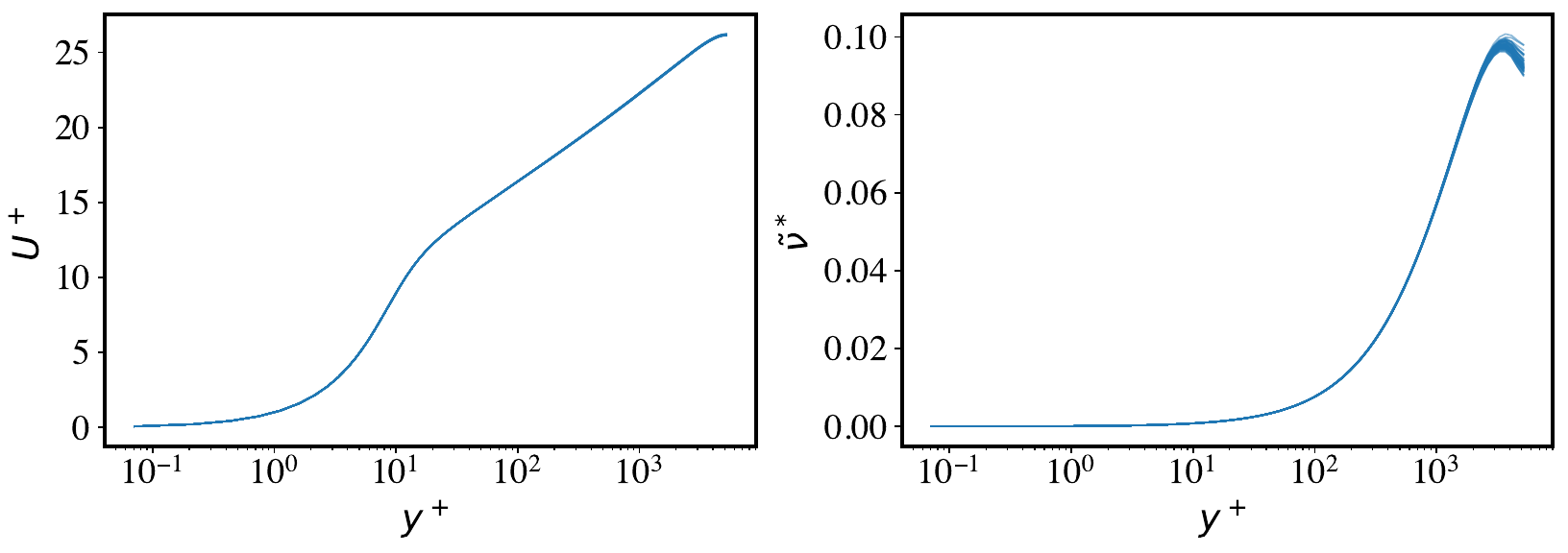}
  \caption{Random steady solution samples of $U^+$ and $\tilde{\nu}^*$ for the turbulent channel flow with the SA model.}
  \label{fig:sa_ensemble}
\end{figure}

\begin{figure}[htbp]
  \centering
  \includegraphics[width=0.7\textwidth]{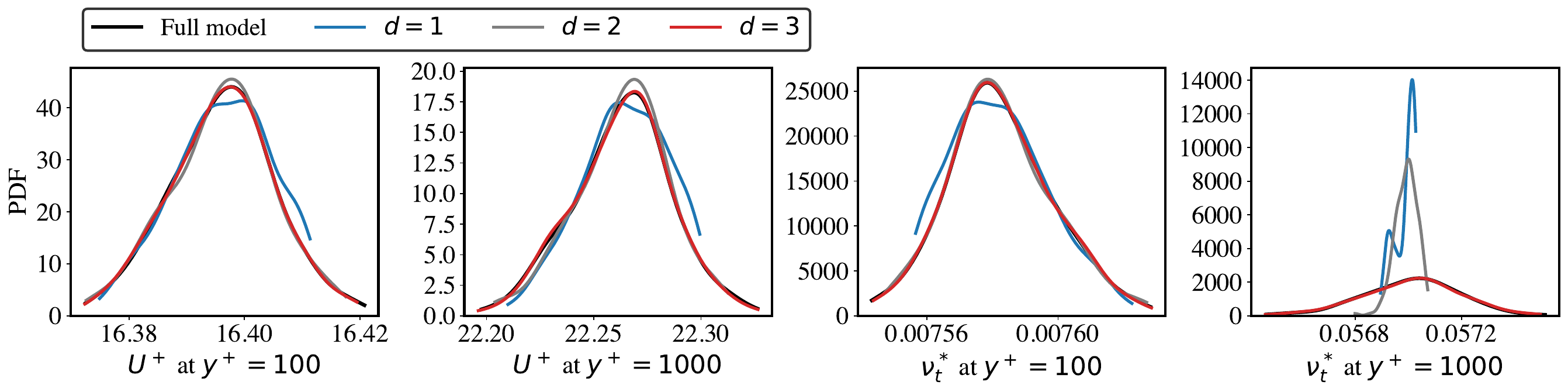}
  \includegraphics[width=0.7\textwidth]{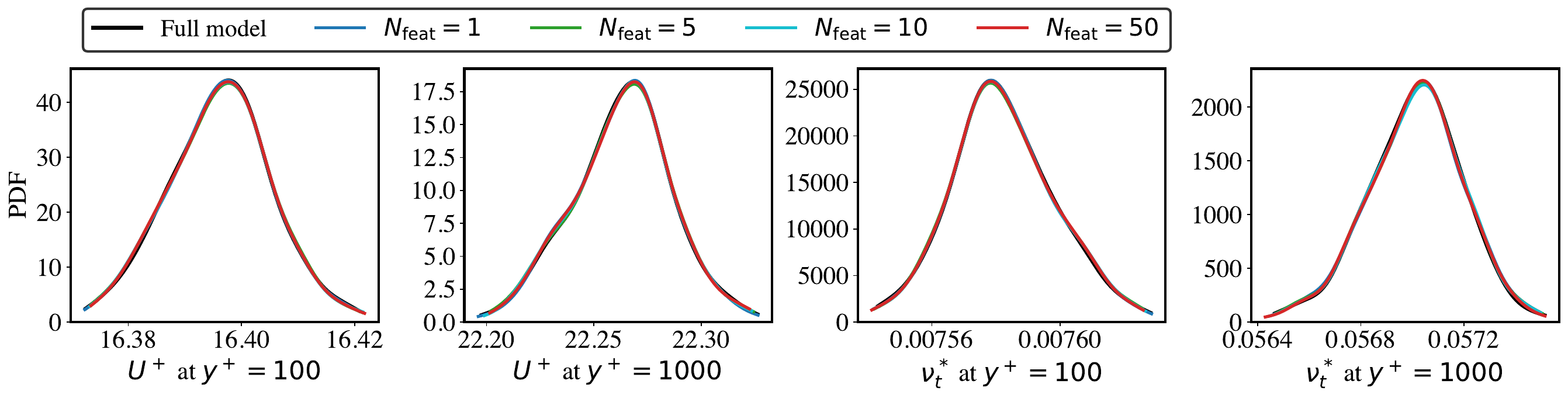}
  \caption{PDFs of $U^+$ and $\nu_t^*$ at $y^+=100$ and $y^+=1000$ obtained with the full model and with the embedding. Top: $d\in\{1,2,3\}$ with $N_{\rm feat}=1$. Bottom: $N_{\rm feat}\in\{1,5,10,50\}$ with $d=3$.}
  \label{fig:pdfsa}
\end{figure}

The steady solutions are obtained using a time marching approach starting from the DNS solution \cite{lee2015direct}, and Fig.~\ref{fig:sa_ensemble} shows random solution samples. Since $p_\xi$ is obtained by first performing a calibration exercise against a DNS \cite{lee2015direct}, the variability induced by $p_\xi$ is less pronounced than for the Lorenz 63 and the Burgers case. However, some variability can still be observed as shown in Fig.~\ref{fig:pdfsa}. The features are obtained by interpolating the solution over 100 points equally spaced in $\log y^+$ space. The QoIs are the mean velocity $U^+$ and the turbulent viscosity $\nu_t^*$ at $y^+=100$ (located in the log-layer), and $y^+=1000$ (located in the outer-layer). 

Before we discuss the results, we introduce a more interpretable error metric for the propagated PDF errors, which allows comparing QoIs of different magnitudes in a single table. This is needed here since the dimension of the embedding is not known a priori, and we wish to quantify how much the embedding dimension affect the propagated uncertainties.   
We note the $W_1(\mu_q, \mu_q')$ obtained from the noise floor experiments  as $W_1^{\rm floor}$; we note the $W_1(\mu_q, \mu_q')$ obtained from the collapsed case as $W_1^{\rm col}$. We then report a normalized error 
\begin{equation}\label{eq:w1_normalized}
  \overline{W_1} = 100\,\frac{W_1 - W_1^{\rm floor}}{W_1^{\rm col} - W_1^{\rm floor}}\ (\%).
\end{equation}
For each QoI, the 1-Wasserstein error is reported and the name of the QoI for which the error is computed is indicated as an argument of $W_1$. In our definition, $\overline{W_1}=0\%$ corresponds to the noise floor and $\overline{W_1}=100\%$ to the collapsed estimate. Since $W_1^{\rm floor}$ is estimated from a finite ensembles, $\overline{W_1}$ can become slightly negative (due to statistical sampling errors), especially when the embedding error is negligible.

The propagated PDF errors are shown in Tab.~\ref{tab:dim_sa} for $N_{\rm feat}=1$. To capture the variability of $\nu_{t}^*$ in the outer layer,  the embedding dimension must be at least $d=3$. We also report the test loss that is observed during training. The test loss steadily reduces as the embedding dimension increases, but stabilizes at $d=4$ (while the propagated PDF errors stabilize at $d=3$). The test loss measures the error on $\chi$ over all local features, including errors that do not affect the four QoIs considered. The test loss is therefore a reasonable criterion to select the embedding dimension, but it may be conservative for a given QoI. The same effect can be observed at lower embedding dimensions: $\overline{W_{1}}(U^+_{100})$, $\overline{W_{1}}(U^+_{1000})$ and $\overline{W_{1}}({\nu_t^*}_{100})$ only marginally improve between $d=1$ and $d=4$ while the test loss function steadily reduces. In the meantime, $\overline{W_{1}}({\nu_t^*}_{1000})$ significantly improves.

\begin{table}[htbp]
\centering
\caption{Normalized 1-Wasserstein error $\overline{W_1}$ \cref{eq:w1_normalized} of the four QoIs (lower is better) and best test loss $\mathcal{L}_{\rm test}$ as a function of the embedding dimension $d$ for the SA channel flow, with $N_{\rm feat}=1$. Since $W_1^{\rm floor}$ is estimated from a finite ensembles, $\overline{W_1}$ can become negative because of statistical sampling errors.}
\label{tab:dim_sa}
\begin{tabular}{llllll}
\hline
$d$ & $\overline{W_{1}}(U^+_{100})$ & $\overline{W_{1}}(U^+_{1000})$ & $\overline{W_{1}}({\nu_t^*}_{100})$ & $\overline{W_{1}}({\nu_t^*}_{1000})$ & $\mathcal{L}_{\rm test}$ \\
\hline
1 & 1.67\% & 4.50\% & 1.53\% & 68.10\% & 0.19 \\
2 & 2.21\% & 2.74\% & 0.90\% & 66.15\% & 0.061 \\
3 & 0.41\% & 1.06\% & 0.51\% & -0.22\% & 0.0049 \\
4 & 0.21\% & 0.48\% & 0.37\% & -0.58\% & 0.0005 \\
5 & 0.65\% & 0.85\% & 0.56\% & 0.12\% & 0.00048 \\
\hline
\end{tabular}
\end{table}

\begin{figure}[htbp]
  \centering
   \includegraphics[width=0.5\textwidth]{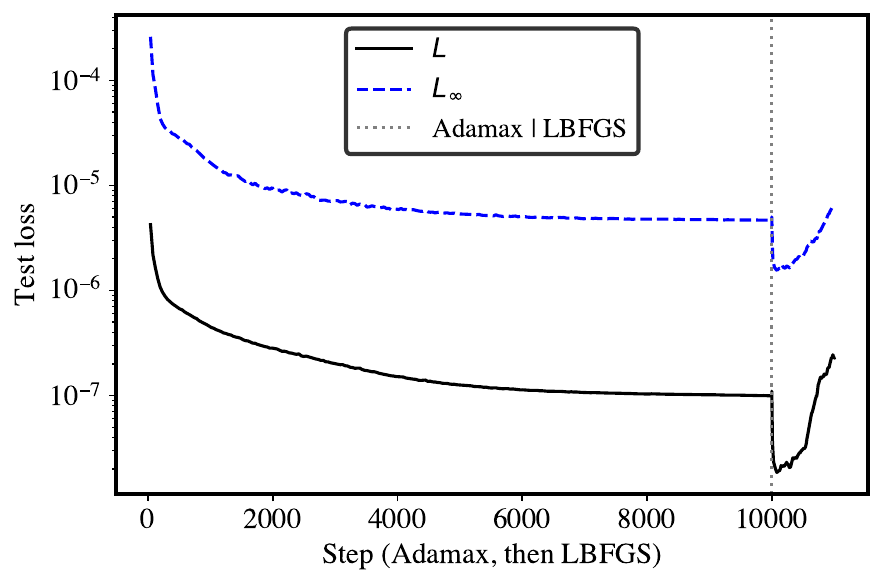}
  \caption{Test losses $\mathcal{L}$ (\mythickline{black}) and $\mathcal{L}_\infty$ (\mythickdashedline{blue}) during the training of the embedding for the turbulent channel flow system, with $N_{\rm feat}=50$ and $d=3$.}
  \label{fig:testloss_sa}
\end{figure}

Similar to the Lorenz 63 and Burgers cases, we show the test $\mathcal{L}$ and $\mathcal{L_{\infty}}$ in Fig.~\ref{fig:testloss_sa}. Compared to the other cases, overfitting can be observed at the end of the LBFGS training. However, $\mathcal{L_{\infty}}$ is still synchronized with $\mathcal{L}$ which means that early stopping using a stopping criterion based on $\mathcal{L}$ would also optimize  $\mathcal{L_{\infty}}$. Given the higher dimensional stochastic space, the overfitting behavior suggests that the batch size used for LBFGS should have been larger than 256. 
       
\begin{figure}[htbp]
  \centering \includegraphics[width=0.7\textwidth]{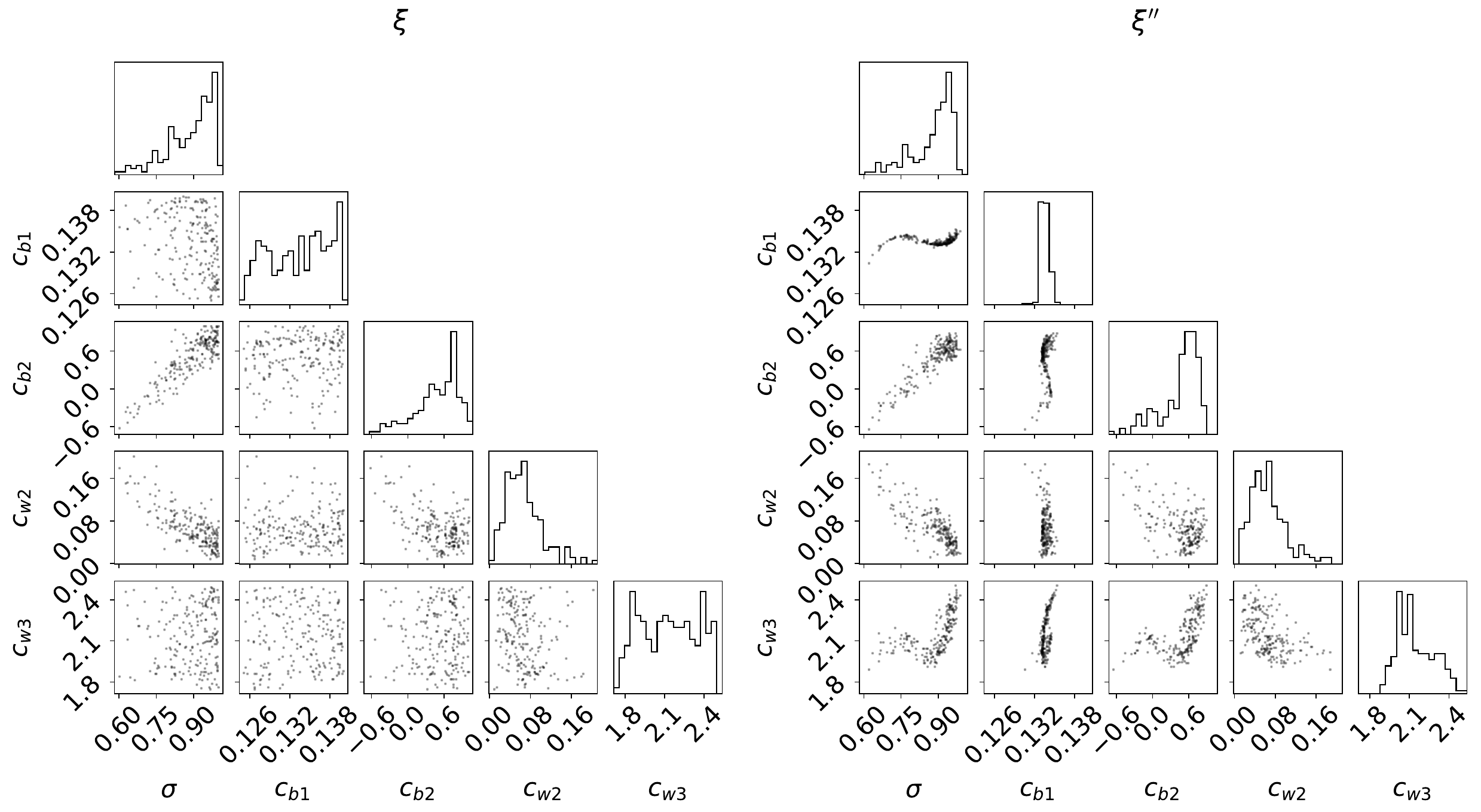}
  \caption{Distributions of the original inputs $\xi$ (left) and reconstructed inputs $\xi''$ (right) for the turbulent channel flow system, with $d=3$ and $N_{\rm feat}=1$.}
  \label{fig:corner_sa}
\end{figure}

The original and reconstructed input PDFs are shown in Fig.~\ref{fig:corner_sa} for the $d=3$ case and $N_{\rm feat}=1$. Compared to the Burgers and Lorenz 63 cases, the joint scatter plots of $\xi''$ clearly show a multidimensional embedding.

The propagated PDFs for the four QoIs are shown in Fig.~\ref{fig:pdfsa}. The top plots confirm what was observed in Tab.~\ref{tab:dim_sa}, where $d<3$ fails at capturing the sensitivity of $\nu_t^*$ in the outer boundary layer ($y^+=1000$). The bottom plots show results similar to the other numerical experiments, where only one forward solve is sufficient to learn an accurate embedding. 

\subsection{Extension to embedding the uncertainty from a Bayesian neural network closure}

The last example considered is that of a closure model whose uncertainty is described by a Bayesian neural network (BNN) \cite{pash2025priori}. The application targeted is one where the closure term is used inside an expensive solver. In our framework, the closure term acts as the intermediate quantity $\chi$. In the case of a BNN, the stochastic dimension (between 1501 and 1523) is much larger than in \Cref{sec:l63,sec:burgers,sec:sa}. The first purpose of this last experiment is to isolate the embedding error incurred with high dimensional stochastic spaces. The second purpose of this experiment is that it allows for a direct comparison with other embedding approaches that do not rely on an intermediate quantity \cite{jantre2023learning}. Propagating the embedded uncertainty through a solver that uses this closure is left for future work.

\paragraph{Bayesian neural network closure}
We consider the BNN of Pash et al.~\cite{pash2025priori}, which learns a closure model for a subfilter-scale scalar dissipation rate, relevant to modeling the propagation of turbulent premixed flames. The BNN is trained on filtered direct numerical simulation data, and aims at replacing simpler closure models in a large-eddy simulation \cite{fiorina2005premixed}.

The weights of the BNN are independent random variables \cite{blundell2015weight} that are the uncertain parameters $\xi$. Following \cite{kendall2017uncertainties}, the uncertain inputs are decomposed as $\xi=(\xi_\mu,\xi_\sigma,\xi_{\rm ale})$, and the BNN closure is 
\begin{equation}\label{eq:bnn}
  \chi(s,\xi) = \chi_\mu(s,\xi_\mu) + \xi_{\rm ale}\,\chi_\sigma(s,\xi_\sigma),
  \qquad \xi_{\rm ale}\sim\mathcal{N}(0,1),
\end{equation}
where $\chi_\mu$ and $\chi_\sigma$ are two inference paths in the neural network that share some weights, and $s\in\mathbb{R}^{N_s}$, with $N_s=10$, are the BNN inputs. In the present case, $s$ plays the role of the local features of \Cref{sec:method}, and $N_\chi=1$. The uncertainty encoded in $\xi_\mu$ is the uncertainty due to training over a finite dataset (\textit{epistemic uncertainty}).  $\xi_{\rm ale}$ and   $\xi_{\sigma}$ encode the coarse-graining uncertainty of the large-eddy simulation (\textit{aleatoric uncertainty}) \cite{appleby2025bnnvis}. A key finding from Ref.~\cite{pash2025priori} is that the epistemic uncertainty for the closure model was two orders of magnitude smaller than the aleatoric uncertainty.

Just like in \Cref{sec:l63,sec:burgers}, the components of $\xi$ are independent, so the dimension of $\xi$ cannot be reduced based on $\xi$ alone. We consider two embedding cases: in the \textit{epistemic} case, $\chi=\chi_{\mu}$ and $\xi=\xi_{\mu}$ with $\dim(\xi)=1501$. In the \textit{epistemic+aleatoric} case, $\chi$ is given by Eq.~\ref{eq:bnn} and $\dim(\xi)=1523$. In both cases, we seek an embedding of dimension $d=1$ and the features $s$ are sampled from the BNN training set. Note that we could look for a higher-dimensional embedding, but $d=1$ is the most stringent test of the embedding, and facilitates the method comparison.

\paragraph{Quantity of interest and metrics}
No forward model is involved and the QoI at a feature $s$ is the closure itself, i.e. $q_s(\xi)=\chi(s,\xi)$. The ensembles A and B are defined as above, with $n_\xi=1000$. 
For each feature $s$, we define the empirical measures
\begin{equation}\label{eq:bnn_empirical}
  \hat{\mu}_{q_s} = \frac{1}{n_\xi}\sum_{j=1}^{n_\xi} \delta_{\chi(s,\xi_B^{(j)})},
  \qquad
  \hat{\mu}'_{q_s} = \frac{1}{n_\xi}\sum_{j=1}^{n_\xi} \delta_{\chi(s,\xi_A^{(j)\prime\prime})},
\end{equation}
and the moments of $\hat{\mu}_{q_s}$,
\begin{equation}\label{eq:bnn_moments}
  m(s) = \frac{1}{n_\xi}\sum_{j=1}^{n_\xi} \chi\big(s,\xi_B^{(j)}\big),
  \qquad
  \sigma(s) = \left[\frac{1}{n_\xi}\sum_{j=1}^{n_\xi} \Big(\chi\big(s,\xi_B^{(j)}\big) - m(s)\Big)^2\right]^{1/2}.
\end{equation}
The moments $m''(s)$ and $\sigma''(s)$ of $\hat{\mu}'_{q_s}$ are defined in the same way. The performance metrics are evaluated on $n_s=1000$ held-out features $s^{(k)} \sim p_{\mathcal{S}}$:
\begin{equation}\label{eq:bnn_rel_err}
  \varepsilon_{m} = 100\,\frac{\sum_{k=1}^{n_s}\big(m(s^{(k)}) - m''(s^{(k)})\big)^2}{\sum_{k=1}^{n_s} m(s^{(k)})^2} ,
  \qquad
  \varepsilon_{\sigma} = 100\,\frac{\sum_{k=1}^{n_s}\big(\sigma(s^{(k)}) - \sigma''(s^{(k)})\big)^2}{\sum_{k=1}^{n_s} \sigma(s^{(k)})^2}
\end{equation}
and
\begin{equation}\label{eq:bnn_w1}
  \langle W_1 \rangle_s = \frac{1}{n_s}\sum_{k=1}^{n_s} W_1\big(\hat{\mu}_{q_{s^{(k)}}},\, \hat{\mu}'_{q_{s^{(k)}}}\big).
\end{equation}

Applying \cref{lem:coupling} at each $s$ and Jensen's inequality,
\begin{equation}\label{eq:bnn_bound}
  \mathbb{E}_{s\sim p_{\mathcal{S}}}\big[W_1(\mu_{q_s},\mu'_{q_s})\big]
  \le \mathbb{E}_{s\sim p_{\mathcal{S}}}\,\mathbb{E}_{\xi\sim p_\xi}\big[\,|\chi(s,\xi)-\chi(s,\xi'')|\,\big]
  \le \sqrt{\mathcal{L}(g,g^\dagger)}.
\end{equation}
Contrary to \cref{cor:loss}, no supremum over features is needed. This is because we can directly sample from $p_{\mathcal{S}}$ (the training set), while in the case of a forward model, the space of features we must be accurate over is that explored by the forward model, which we do not control.

\paragraph{Methods compared}
We compare our approach (NUE) to active subspace approaches~\cite{constantine2014active,jantre2023learning} and two naive reductions. Active subspace approaches require a scalar function of $\xi$, so $\chi(s,\xi)$ must first be \textit{scalarized}. Consistently with~\cite{jantre2023learning}, we consider a mean scalarization (\textit{AS-Mean}) and a mean squared error scalarization (\textit{AS-MSE}),
\begin{equation}\label{eq:as_scalar}
  \overline{\chi}_{\rm mean}(\xi) = \frac{1}{N_{\rm train}}\sum_{i=1}^{N_{\rm train}} \chi(s^{(i)},\xi),
  \qquad
  \overline{\chi}_{\rm MSE}(\xi) = \frac{1}{N_{\rm train}}\sum_{i=1}^{N_{\rm train}} \big(\chi(s^{(i)},\xi) - y^{(i)}\big)^2,
\end{equation}
where $(s^{(i)},y^{(i)})_{i=1}^{N_{\rm train}}$ is the training dataset of the BNN. Since we seek an embedding of dimension $d=1$, for each scalarization $\overline{\chi}$, the active direction $v_{\rm AS}$ is the leading eigenvector of $C=\mathbb{E}_{\xi\sim p_\xi}\big[\nabla_\xi\overline{\chi}(\xi)\,\nabla_\xi\overline{\chi}(\xi)^\top\big]$, and the embedding is $g(\xi)=v_{\rm AS}^\top(\xi-\overline{\xi})$, $g^\dagger(\xi')=\overline{\xi}+v_{\rm AS}\,\xi'$, with $\overline{\xi}=\mathbb{E}_{p_\xi}[\xi]$.
 
A naive approach is to keep a single component $\xi_{i^\star}$ of $\xi$ and replace the others with their mean, i.e., $\xi''_i=\xi_i$ if $i=i^\star$ and $\xi''_i=\mathbb{E}(\xi_i)$ otherwise. We explore two methods for this approach. The \textit{noise-to-signal (NSR)} method selects the component with the largest noise-to-signal ratio, $i^\star=\operatorname{argmax}_i\,\sigma(\xi_i)/|\mathbb{E}(\xi_i)|$. The \textit{signal-to-noise (SNR)} method selects the component with the largest signal-to-noise ratio, $i^\star=\operatorname{argmax}_i\,|\mathbb{E}(\xi_i)|/\sigma(\xi_i)$.

\paragraph{Epistemic uncertainty}

Table~\ref{tab:bnn_epi} shows the performance metrics of the embeddings when applied to the epistemic portion of the BNN. All methods preserve the mean prediction, and the methods mainly differ in how much of the epistemic uncertainty they retain. NUE outperforms all other methods on $\varepsilon_\sigma$ and $\langle W_1\rangle_s$. NSR and SNR retain almost none of the epistemic uncertainty, and $\langle W_1\rangle_s$ is then close to the value obtained by collapsing $\xi$ to its mean.

\begin{table}[htbp]
\centering
\caption{Embedding error metrics (\cref{eq:bnn_rel_err,eq:bnn_w1}) for the epistemic BNN case ($\dim(\xi)=1501$, $d=1$). Best values are in bold.}
\label{tab:bnn_epi}
\begin{tabular}{llll}
\hline
Method & $\varepsilon_m$& $\varepsilon_{\sigma}$ & $\langle W_1 \rangle_s$ \\
\hline
NUE & \textbf{1.24e-06 \%} & \textbf{10.6 \%} & \textbf{0.000107} \\
AS-Mean & 1.85e-06  \% & 56.9 \% & 0.000139 \\
AS-MSE & 2.2e-06  \% & 37.6 \% & 0.000134 \\
NSR & 1.92e-06  \% & 99.8 \% & 0.0002 \\
SNR & 1.93e-06  \% & 98.4  \% & 0.000198 \\
\hline
\end{tabular}
\end{table}

\begin{figure}[htbp]
  \centering
  \includegraphics[width=0.7\textwidth]{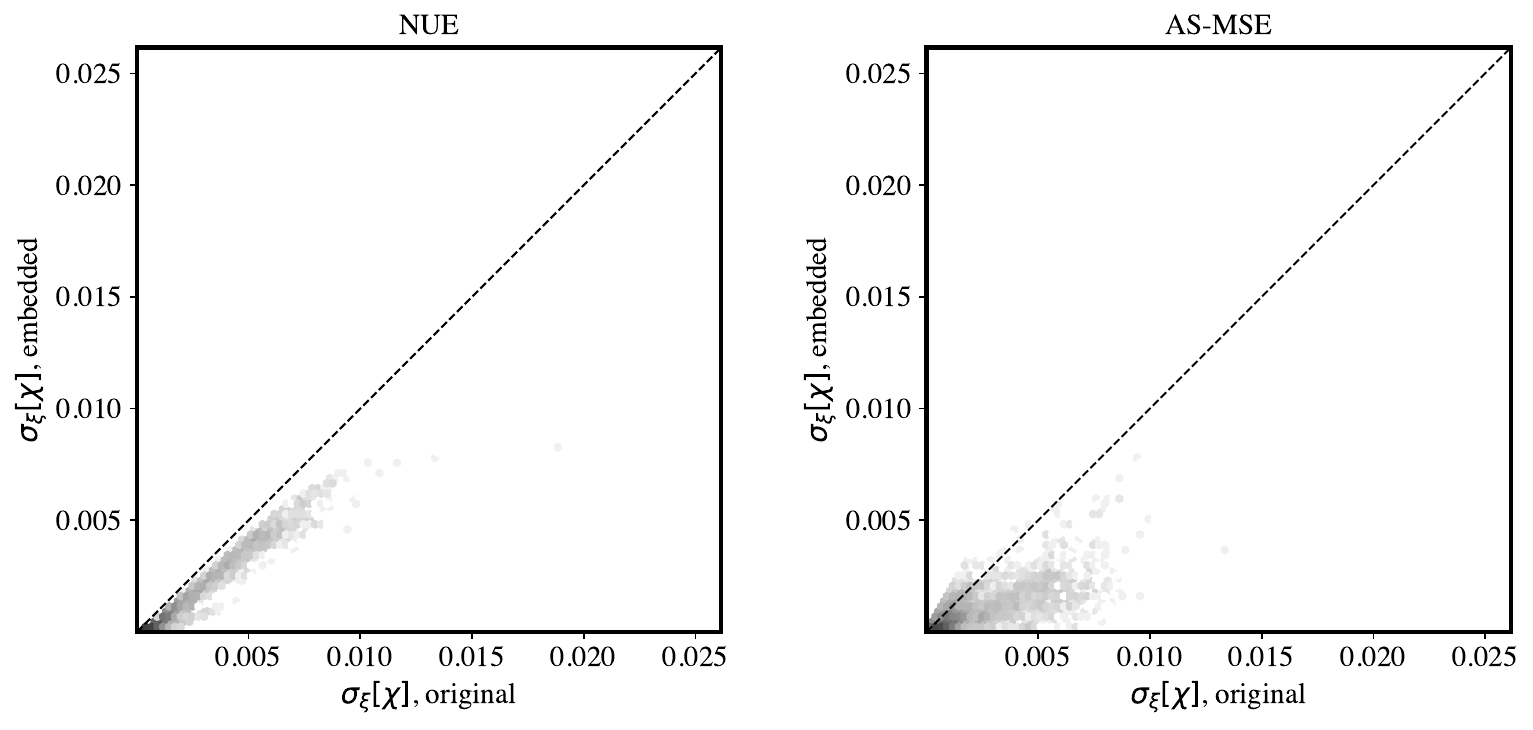}
  \includegraphics[width=0.7\textwidth]{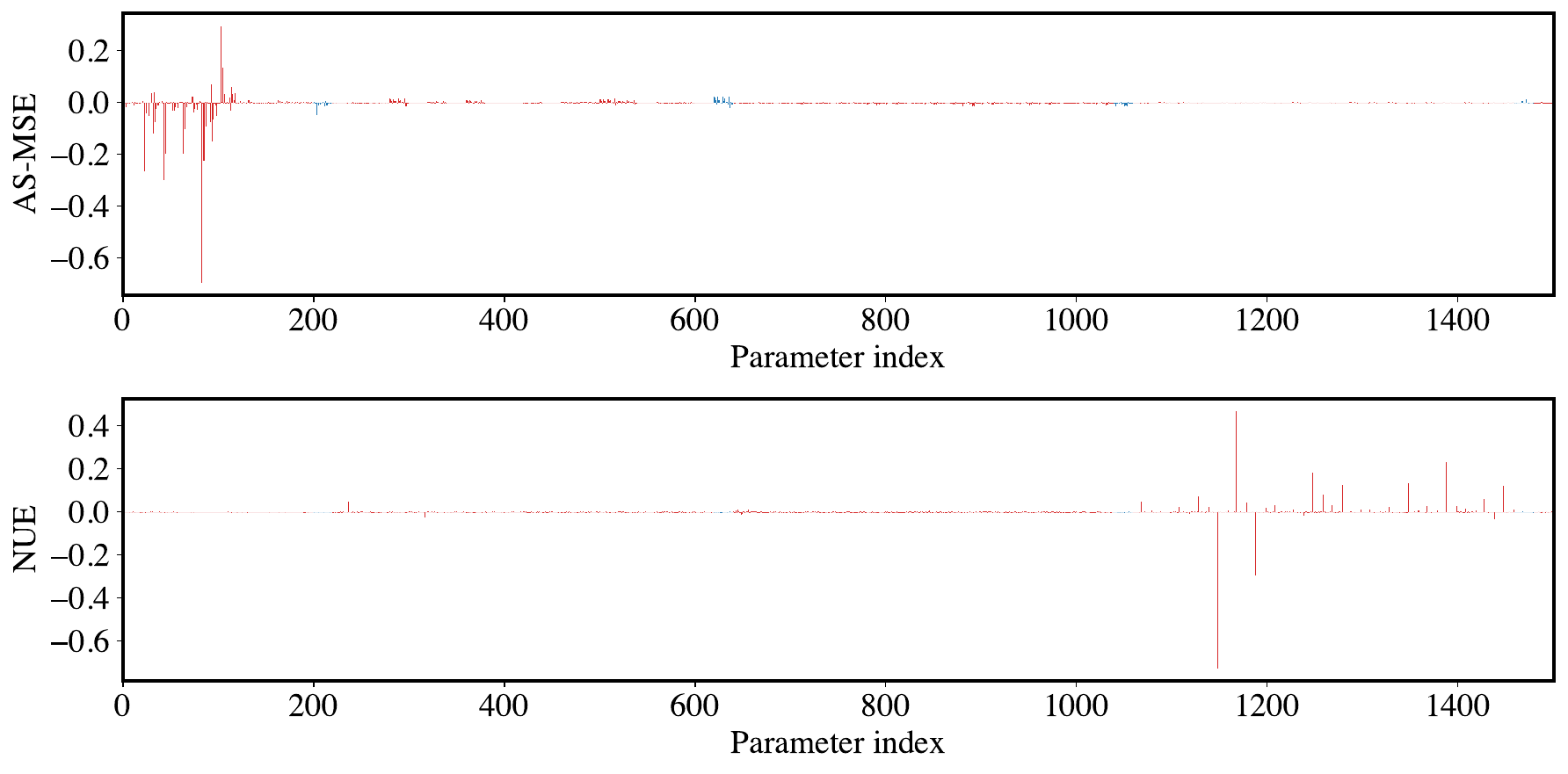}
  \caption{Epistemic BNN case. Top: parity plot of the epistemic standard deviation $\sigma''(s)$ of the embedded BNN against $\sigma(s)$ of the original BNN, for NUE and AS-MSE, on held-out features. Bottom: components of the AS-MSE active direction and of the first principal component of $\xi''$ obtained with NUE. Weights are ordered from the input layer (left) to the output layer (right).}
  \label{fig:bnn_epi}
\end{figure}

Figure~\ref{fig:bnn_epi} (top) shows the parity plot of the epistemic uncertainty captured by the NUE and the AS-MSE method, compared to the original BNN's. It is clear that the NUE method captures more accurately the uncertainty of the original BNN. The AS-MSE approach introduce a larger bias in the epistemic uncertainty captured by the embedded BNN. In the bottom plot, we show the difference between the active direction identified by AS-MSE and the first principal component of $\xi''$. The weights are ordered from the input (left) to the output layer (right). The active direction along the weight space is inherently different between AS-MSE and NUE. While AS-MSE primarily involves layers close to the input in the active direction, NUE involves the final layer. Interestingly, using the final layer as the only variational layer of a BNN is a typical strategy to make Bayesian inference tractable yet accurate in neural networks \cite{zeng2018relevance,snoek2015scalable,kristiadi2020being}.

\paragraph{Epistemic+aleatoric uncertainty}

The metrics for the epistemic+aleatoric case are given in Tab.~\ref{tab:bnn_ale}. Since the aleatoric uncertainty dominates the total uncertainty, keeping $\xi_{\rm ale}$ alone already captures most of the uncertainty. NSR selects $\xi_{\rm ale}$ because $\mathbb{E}(\xi_{\rm ale})=0$, and it performs on par with NUE though NUE is more accurate on $\varepsilon_m$ and $\langle W_1\rangle_s$. Unlike NSR, NUE reaches this accuracy without assuming how the uncertainty manifests in the BNN. Both active subspace methods are about an order of magnitude less accurate on $\langle W_1\rangle_s$.

\begin{table}[htbp]
\centering
\caption{Embedding error metrics (\cref{eq:bnn_rel_err,eq:bnn_w1}) for the epistemic+aleatoric BNN case ($\dim(\xi)=1523$, $d=1$). Best values are in bold.}
\label{tab:bnn_ale}
\begin{tabular}{llll}
\hline
Method & $\varepsilon_m$ & $\varepsilon_\sigma$ & $\langle W_1\rangle_s$ \\
\hline
NUE & \textbf{0.0203 \%} & 0.0878  \% & \textbf{0.00185} \\
AS-Mean & 0.177 \% & 68.0 \%  & 0.0193 \\
AS-MSE & 0.359 \% & 46.8  \% & 0.0175 \\
NSR & 0.0204 \% & \textbf{0.0803  \%} & 0.00186 \\
SNR & 0.0226 \% & 100  \% & 0.0246 \\
\hline
\end{tabular}
\end{table}

\section{Conclusions}
\label{sec:conclusions}

This work proposed neural uncertainty embedding (NUE), a method that is non-intrusive and reduces the dimension of the stochastic space before propagating uncertainty through an expensive forward model. The method targets models in which the uncertain inputs $\xi$ affect the solution only through an intermediate quantity $\chi$, such as a closure or a source term, whose algebraic form is known. The main takeaway is that the exploration of the high-dimensional stochastic space is moved from the expensive forward model to the intermediate quantity, which is cheap to evaluate. The uncertainty then only needs to be propagated through the forward model on the dimensions $d < \dim(\xi)$.

Because the loss only involves evaluations of $\chi$, constructing the embedding does not require input--QoI pairs. Instead, full-model solves are only needed to sample local features. In our experiments, a single full-model solve was sufficient to learn an embedding that reproduced the QoI distributions. We also verified that the same embedding was QoI-agnostic. This relies on the local features visited by one solve being representative of those visited for other values of $\xi$. If changing $\xi$ moves the system into a different dynamical regime, more forward solves could be needed to build an accurate embedding.

We derived bounds on $W_1(\mu_q,\mu_q')$ in terms of the embedding error for steady (\cref{thm:steady}) and unsteady (\cref{thm:unsteady}) models. In all cases, $\mathcal{L}_\infty$ decreased in concert with $\mathcal{L}$, which supports training with $\mathcal{L}$ as a proxy. We note that for Lorenz 63, $W_1(\mu_q,\mu_q')$ grew at the same rate as a noise floor baseline, which indicates that \cref{thm:unsteady} could be overly conservative.

We extended the embedding approach to the uncertainty of a Bayesian neural network closure. The stochastic dimension was reduced from $\dim(\xi)=1501$ (epistemic) and $\dim(\xi)=1523$ (epistemic+aleatoric) to $d=1$. NUE outperformed active subspace embeddings and did not require scalarization operations. For epistemic uncertainty, the direction identified by NUE concentrated on the final layer, consistent with last-layer Bayesian neural network approaches, but inconsistent with active subspace predictions.

As future work, first, we plan to apply NUE to Reynolds-averaged Navier--Stokes (RANS) simulations of multidimensional flows with uncertain turbulence model coefficients. Second, in unsteady systems, relevant quantities of interest for design problems often involve time-averaged quantities, which were not considered here. An immediate target problem could involve the BNN considered here, included into a large-eddy simulation. Third, the computational benefits of NUE are not yet demonstrated since we did not combine the reduced stochastic space with stochastic collocation or surrogate-based propagation.

\appendix
\section{Proofs of the error bounds}\label{app:proofs}
 
\begin{proof}[Proof of \cref{lem:coupling}]
By definition of the 1-Wasserstein distance

\[W_1(\mu_q,\mu_q')=\inf_{\gamma\in\Pi(\mu_q,\mu_q')}\int|x-y|\,d\gamma(x,y), \]

where $\Pi(\mu_q,\mu_q')$ the set of couplings with marginals $\mu_q$ and $\mu_q'$.

Consider the functions $\pi_1(x,y) = x$, and $\pi_2(x,y)=y$, and $\Phi:\Xi\to\mathbb{R}\times\mathbb{R}$, $\Phi(\xi)=\big(q(\mathcal{M}(\xi)),\,q(\mathcal{M}(g^\dagger\circ g(\xi)))\big)$. These functions induce pushforward distributions that match $\mu_q$ and $\mu_q'$

\[ (\pi_1)_\# (\Phi_\# p_\xi)=\mu_q \]

\[ (\pi_2)_\# (\Phi_\# p_\xi)=\mu_q' \]

It follows that $(\Phi_\# p_\xi)$ is a coupling between $\mu_q$ and $\mu_q'$.

Therefore \[ W_1 (\mu_q, \mu_q') \leq \int|x-y|\,d(\Phi_{\#} p_{\xi}) (x,y) \]

Changing variables through the pushforward measures

\[ \int|x-y|\,d(\Phi_{\#} p_{\xi})(x,y)=\mathbb{E}_{\xi\sim p_\xi}\big[\,|q(\mathcal{M}(\xi))-q(\mathcal{M}(\xi''))|\,\big]. \]

Therefore

\[ W_1 (\mu_q, \mu_q') \leq \mathbb{E}_{\xi\sim p_\xi}\big[\,|q(\mathcal{M}(\xi))-q(\mathcal{M}(\xi''))|\,\big]. \]

Which proves Eq.~\ref{eq:coupling}.
\end{proof}

\begin{lemma}[Residual forcing]\label{lem:residualforcing}
If (A1), $\forall u\in\mathcal{K}, \forall \xi \in \Xi$, $\|\mathcal{R}(u,\xi)-\mathcal{R}(u,\xi'')\|_h\le L_{\mathcal{F}}\,\varepsilon(\xi)$.
\end{lemma}
\begin{proof}
Let $u \in \mathcal{K}$, using (A1), 
\[\|\mathcal{R}(u,\xi)-\mathcal{R}(u,\xi'')\|_h=\|\mathcal{F}(u,\boldsymbol{\chi}(u,\xi))-\mathcal{F}(u,\boldsymbol{\chi}(u,\xi''))\|_h\le L_{\mathcal{F}}\|\boldsymbol{\chi}(u,\xi)-\boldsymbol{\chi}(u,\xi'')\|_h.\]

Using Eq.~\ref{eq:eps}, \[ \|\boldsymbol{\chi}(u,\xi)-\boldsymbol{\chi}(u,\xi'')\|_h \leq \varepsilon(\xi), \]

this implies \[\|\mathcal{R}(u,\xi)-\mathcal{R}(u,\xi'')\|_h \le L_{\mathcal{F}} \varepsilon(\xi). \]
\end{proof}

\begin{lemma}[Gr\"onwall]\label{lem:gronwall}
Let $y:[0,T]\to\mathbb{R}$ be differentiable, let $y(0)=0$, let $b > 0$, and let $a\ge0$. If $y'(t)\le b \,y(t)+ a$ $\forall t\in[0,T]$, then
\begin{equation*}
  y(t)\le \frac{a}{b}\big(e^{b t}-1\big),  \forall t\in[0,T].
\end{equation*}
\end{lemma}
\begin{proof}
Similar lemma and accompanying proofs are available elsewhere \cite[Lemma 1.4.1]{quarteroni1994numerical}, however, we could not find the exact version of the Gr\"onwall inequality needed here, so we added a dedicated proof here.
Let $t\in [0, T]$, starting from 
\[ y'(t)\le b\,y(t)+a \]
and multiplying by $e^{-b t}>0$, we get
\[ e^{-b t }y'(t) - b e^{-b t}\,y(t) \leq a e^{-b t}. \]

\[\frac{d}{dt}\left(e^{-b t }y(t)\right) \leq a e^{-b t}. \]
We can then integrate between $[0, t]$,
\[ e^{-b t }y(t)  \leq \left[ -\frac{a}{b} e^{-b s} \right]^{s=t}_{s=0} = \frac{a}{b}(1-e^{-b t}) \]
and multiplying by $e^{b t }$ gives
\[ y(t)  \leq \frac{a}{b}(e^{b t} -1). \]
\end{proof}

\begin{proof}[Proof of \cref{thm:unsteady}]
Let $\xi \in \Xi$, we simplify the notation as $u(t)=u(t;\xi)$. Let $e(t)=u(t)-u''(t)$, with $e(0)=0$.

\[
  \frac{de}{dt}= \mathcal{R}(u,\xi)-\mathcal{R}(u'',\xi'')
\]

\[
  \frac{de}{dt}=\big[\mathcal{R}(u,\xi)-\mathcal{R}(u'',\xi)\big]+\big[\mathcal{R}(u'',\xi)-\mathcal{R}(u'',\xi'')\big].
\]
Using (A2), we can bound the first term of the right hand side ($L_{\mathcal{R}}\|e\|_h$). Using \cref{lem:residualforcing}, we can bound the second right hand side term with $L_{\mathcal{F}}\,\varepsilon(\xi)$. 

This gives 
\[
    \Big\|\frac{de}{dt}\Big\|_h \le L_{\mathcal{R}}\|e\|_h + L_{\mathcal{F}}\,\varepsilon(\xi). 
\]

Integrating $\frac{de}{dt}$ between 0 and t, and using the triangle inequality
\[ \|e(t)\|_h \leq \int_0^t \| \frac{de}{ds} \|_h ds. \]
Substituting with the upper bound of  $\|\frac{de}{dt}\|$
\[
  \|e(t)\|_h\le y(t) \equiv \int_0^t \big( L_{\mathcal{R}}\|e\|_h + L_{\mathcal{F}}\,\varepsilon(\xi)\big) ds. 
\]
Differentiating with respect to time, and bounding $\|e(t)\|_h$ with $y(t)$
\[ 
y'(t) \leq L_{\mathcal{R}}\,y(t) +  L_{\mathcal{F}}\,\varepsilon(\xi). 
\]
Using \cref{lem:gronwall} where $a= L_{\mathcal{F}}\,\varepsilon(\xi)$ and $b = L_{\mathcal{R}}$, we get Eq.~\ref{eq:unsteady_state}:
\[ 
\| e(t)\|_h \leq y(t) \leq \frac{L_{\mathcal{F}} \,\varepsilon(\xi)}{L_\mathcal{R}} (e^{L_\mathcal{R}t} -1) = L_{\mathcal{F}} \,\varepsilon(\xi) \varphi(t).
\]
Recalling that $e(t)=u(t)-u''(t)$, we now bound the QoI error, using (A4)
\[
  |q(u)-q(u'')| \le L_q \sup_{t\in[0,T]} \|e(t)\|_h \le L_q L_{\mathcal{F}}\,\varepsilon(\xi) \sup_{t\in[0,T]} \varphi(t).
\]
Since $\varphi$ is strictly increasing, $\forall \xi\in\Xi$,
\[
  |q(\mathcal{M}(\xi))-q(\mathcal{M}(\xi''))| \le L_q L_{\mathcal{F}}\,\varphi(T)\,\varepsilon(\xi).
\]
Taking the expectation over $\xi\sim p_\xi$,
\[
  \mathbb{E}_{\xi\sim p_\xi}\big[|q(\mathcal{M}(\xi))-q(\mathcal{M}(\xi''))|\big] \le L_q L_{\mathcal{F}}\,\varphi(T)\,\mathbb{E}_{\xi\sim p_\xi}[\varepsilon(\xi)].
\]
Using \cref{lem:coupling}, we get Eq.~\ref{eq:unsteady_w1}
\[
  W_1(\mu_q, \mu_q') \le L_q L_{\mathcal{F}}\,\varphi(T)\,\mathbb{E}_{\xi\sim p_\xi}[\varepsilon(\xi)].
\]

\end{proof}

\begin{proof}[Proof of \cref{thm:steady}]
Let $\xi\in\Xi$, we use the following notations $u^*=u^*(\xi)$ and $u''^*=u^*(\xi'')$, i.e.
\[
  \mathcal{R}(u^*,\xi)=0, \qquad \mathcal{R}(u''^*,\xi'')=0.
\]
We note $e=u^*-u''^*$.
Using (A3) with $u=u^*$ and $v=u''^*$,
\[
  \alpha\|e\|_h^2 \le -\langle\mathcal{R}(u^*,\xi)-\mathcal{R}(u''^*,\xi),\,e\rangle_h = \langle\mathcal{R}(u''^*,\xi),\,e\rangle_h =  \langle\mathcal{R}(u''^*,\xi)-\mathcal{R}(u''^*,\xi''),\,e\rangle_h
\]
using the Cauchy--Schwarz inequality and \cref{lem:residualforcing},
\[
  \alpha\|e\|_h^2 \le \|\mathcal{R}(u''^*,\xi)-\mathcal{R}(u''^*,\xi'')\|_h\,\|e\|_h \le L_{\mathcal{F}}\,\varepsilon(\xi)\,\|e\|_h .
\]
If $\|e\|_h=0$, Eq.~\ref{eq:steady_state} always holds.
If $\|e\|_h>0$, dividing by $\alpha \|e\|_h$ gives  Eq.~\ref{eq:steady_state}
\[
  \|e\|_h  \le \frac{L_{\mathcal{F}}\,\varepsilon(\xi)}{\alpha} .
\]
Using (A4), $\forall\xi\in\Xi$,
\[
  |q(\mathcal{M}(\xi))-q(\mathcal{M}(\xi''))| = |q(u^*)-q(u''^*)| \le L_q\|e\|_h \le \frac{L_qL_{\mathcal{F}}}{\alpha}\,\varepsilon(\xi).
\]
Taking the expectation over $\xi\sim p_\xi$,
\[
  \mathbb{E}_{\xi\sim p_\xi}\big[|q(\mathcal{M}(\xi))-q(\mathcal{M}(\xi''))|\big] \le \frac{L_qL_{\mathcal{F}}}{\alpha}\,\mathbb{E}_{\xi\sim p_\xi}[\varepsilon(\xi)].
\]
Using \cref{lem:coupling} we get Eq.~\ref{eq:steady_w1}
\[  W_1(\mu_q, \mu_q') \le \frac{L_qL_{\mathcal{F}}}{\alpha}\,\mathbb{E}_{\xi\sim p_\xi}[\varepsilon(\xi)].  \]

\end{proof}

\begin{proof}[Proof of \cref{cor:loss}]

Let $\xi\in\Xi$ and $u\in\mathcal{K}$
\[
  \|\boldsymbol{\chi}(u,\xi)-\boldsymbol{\chi}(u,\xi'')\|_h^2=\frac{1}{N_g}\sum_{i=1}^{N_g}\|\chi(s_i(u),\xi)-\chi(s_i(u),\xi'')\|^2 .
\]
Each term of the sum, and therefore the average is bounded by the largest error over $\mathcal{S}$,
\[
  \|\boldsymbol{\chi}(u,\xi)-\boldsymbol{\chi}(u,\xi'')\|_h^2\le\sup_{s\in\mathcal{S}}\|\chi(s,\xi)-\chi(s,\xi'')\|^2 .
\]
Since the right-hand side does not depend on $u$, taking the supremum over $u\in\mathcal{K}$ and using Eq.~\ref{eq:eps} gives
\[
  \varepsilon(\xi)^2\le\sup_{s\in\mathcal{S}}\|\chi(s,\xi)-\chi(s,\xi'')\|^2 .
\]
Using Jensen's inequality, applied to the convex function $x \mapsto x^2$,
\[
  \mathbb{E}_{\xi\sim p_\xi}[\varepsilon(\xi)]\le\sqrt{\mathbb{E}_{\xi\sim p_\xi}[\varepsilon(\xi)^2]}\le\sqrt{\mathcal{L}_\infty(g,g^\dagger)}.
\]
Substituting into Eq.~\ref{eq:unsteady_w1} for unsteady models (resp.\ Eq.~\ref{eq:steady_w1} for steady models) gives Eq.~\ref{eq:w1_loss}.
\end{proof}

\section*{Acknowledgments}
This work was authored in part by National Laboratory of the Rockies for the U.S. Department of Energy (DOE) under Contract No. DE-AC36-08GO28308. This work was supported by the DOE's Advanced Scientific Computing Research (ASCR) AI for Science program. The research was performed using computational resources sponsored by the Department of Energy's Office of Critical Minerals and Energy Innovation and located at the National Laboratory of the Rockies. The views expressed in the article do not necessarily represent the views of the DOE or the U.S. Government. The U.S. Government retains and the publisher, by accepting the article for publication, acknowledges that the U.S. Government retains a nonexclusive, paid-up, irrevocable, worldwide license to publish or reproduce the published form of this work, or allow others to do so, for U.S. Government purposes.

\bibliographystyle{siamplain}
\bibliography{references}

\end{document}